\documentclass[letterpaper,twocolumn,10pt]{article}
\ifdefined\pdfoutput\pdfoutput=1\fi

\usepackage{array}
\usepackage{times}
\usepackage{usenix}
\ifdefined\XeTeXversion
\microtypesetup{kerning=false,spacing=false}
\fi
\usepackage{setspace}
\usepackage{graphicx}
\usepackage{multirow}
\usepackage{tcolorbox} 
\usepackage{amsmath}
\usepackage[normalem]{ulem}
\usepackage{amsthm}
\usepackage{centernot}
\usepackage{amssymb}
\usepackage{alltt}
\usepackage{listings}
\usepackage[position=bottom]{subfig}
\ifdefined\XeTeXversion\else
\usepackage{breakurl}
\fi
\usepackage{fancyvrb}
\usepackage{relsize}
\usepackage{soul}
\usepackage{array}
\usepackage{booktabs}
\usepackage{enumitem}
\usepackage{currfile}
\usepackage{tikz}
\usepackage{pbox}
\usepackage{xstring}
\usepackage{xspace}
\usepackage{epstopdf}
\usepackage{graphicx}
\usepackage{float}
\usepackage{makecell}
\usepackage{url}
\usepackage{algorithm}
\usepackage{algpseudocode}
\usepackage[symbol]{footmisc}

\definecolor[named]{ACMPurple}{cmyk}{0.55,1,0,0.15}
\hypersetup{
  colorlinks,
  linkcolor={green!80!black},
  citecolor={ACMPurple},
  urlcolor={blue!70!black}
}

\algnewcommand\algorithmicforeach{\textbf{for each}}
\algdef{S}[FOR]{ForEach}[1]{\algorithmicforeach\ #1\ \algorithmicdo}
\makeatletter
\newcommand{\mybox}[1]{%
  \setbox0=\hbox{#1}%
  \setlength{\@tempdima}{\dimexpr\wd0+4pt}%
  \begin{tcolorbox}[colback={blue!50},boxrule=0.1pt,arc=2pt,
      left=1pt,right=0pt,top=1pt,bottom=1pt,boxsep=0pt,width=\@tempdima]
    #1
  \end{tcolorbox}
}
\makeatother

\makeatletter
\def\url@leostyle{%
  \@ifundefined{selectfont}{\def\UrlFont{\sf}}{\def\UrlFont{\small\ttfamily}}}
\makeatother
\floatstyle{boxed}
\newfloat{aside}{bth!}{lop}
\floatname{aside}{Aside}

 \usetikzlibrary{calc}
\makeatletter
\def\mfontsize{\f@size}

\makeatother

\makeatletter
\renewcommand{\paragraph}{\@startsection{paragraph}{4}{\z@}%
  {-.15\baselineskip \@plus -.6\p@ \@minus -.06\p@}%
  {-2.1\p@}%
  {\normalfont\normalsize\bfseries}}
\makeatother

\makeatletter
\newcommand{\sqbox}{%
    \collectbox{%
        \@tempdima=\dimexpr\width-\totalheight\relax
        \ifdim\@tempdima<\z@
            \fbox{\hbox{\hspace{-.5\@tempdima}\BOXCONTENT\hspace{-.5\@tempdima}}}%
        \else
            \ht\collectedbox=\dimexpr\ht\collectedbox+.5\@tempdima\relax
            \dp\collectedbox=\dimexpr\dp\collectedbox+.5\@tempdima\relax
            \fbox{\BOXCONTENT}%
        \fi
    }%
}
\makeatother

\begin{document}
\newcommand{\beforecaption}{\begin{spacing}{1.2}}
\newcommand{\aftercaption}{\end{spacing}}
\newcommand{\rcaption}[3]{{\beforecaption\caption{\label{#1}{\bf \small #2 } {\em #3}}\aftercaption}}

\newcommand{\sref}[1]{\S\ref{#1}}

\newcommand{\conjname}{{LABS}}
\newcommand{\graybox}[1]{%
  \begin{tcolorbox}[colback=gray!15,colframe=gray!15,boxrule=0pt,arc=2pt,
    left=4pt,right=4pt,top=3pt,bottom=3pt]
  #1
  \end{tcolorbox}}
\newcommand{\sysname}{{Fractal}}
\newcommand{\sysnamebig}{{\sysname}}

\newcommand{\pgcopyname}{{PG-Copy}}
\newcommand{\neonlocalname}{{Neon-Local}}

\newcommand{\sharenothingname}{\textit{Shared-Nothing}}
\newcommand{\sharestoragename}{\textit{Shared-Storage}}
\newcommand{\shareeverythingname}{\textit{Shared-Everything}}
\newcommand{\cxlstoragename}{\textit{CXL-as-Storage}}

\definecolor{rstepcolor}{HTML}{7B2CBF}
\definecolor{wstepcolor}{HTML}{E8590C}
\DeclareRobustCommand{\rstep}[1]{\tikz[baseline=(s.base)]\node[draw=rstepcolor,text=rstepcolor,circle,line width=0.4pt,inner sep=0.6pt,font=\normalfont\sffamily\scriptsize](s){#1};}
\DeclareRobustCommand{\wstep}[1]{\tikz[baseline=(s.base)]\node[fill=wstepcolor,text=white,circle,inner sep=0.9pt,font=\normalfont\sffamily\bfseries\scriptsize](s){#1};}
\DeclareRobustCommand{\cstep}[1]{\tikz[baseline=(s.base)]\node[draw,circle,line width=0.4pt,inner sep=0.6pt,font=\normalfont\sffamily\scriptsize](s){#1};}

\date{}

\title{\resizebox{\textwidth}{!}{Fractal: Navigating the LABS Trade-off in Branchable Databases with CXL Shared Memory}}
\author{
{\rm Jiyu Hu}, 
{\rm Kiran Hombal}, 
{\rm Shreesha G. Bhat}, 
{\rm Ramnatthan Alagappan}, 
{\rm Aishwarya Ganesan}\\
University of Illinois Urbana-Champaign
} 

\maketitle

\noindent
\textbf{\em Abstract.} AI agents increasingly explore by creating many short-lived {\em branches} of a database. Such workloads demand scalability, low access latency, and low branching latency from a branchable database. We identify the {\em \conjname\ trade-off} among these properties and show that existing branchable databases optimize two of them and heavily sacrifice the third. We observe that {\em CXL shared memory} enables a better point in the \conjname\ space because data in CXL memory is shared by many hosts and yet is close to every one of them. Based on this insight, we build \sysname, the first branchable database to share the data of all branches in CXL memory. \sysname\ addresses CXL's lack of cache coherence across hosts with {\em branch-point coherence}, a novel approach that exploits how branches share data to enforce coherence only when a branch is created, so accesses incur no coherence overhead. \sysname\ further uses many novel design techniques to achieve a better point in the \conjname\ space than existing branchable databases.

\section{Introduction} 
\label{sec-intro}

An emerging class of {branchable databases} lets applications create {\em branches} of a database. A branch is a logically separate copy of the database that evolves independently. Many databases today, like Neon~\cite{neon}, Dolt~\cite{dolt}, Lakebase~\cite{lakebase}, and others~\cite{xata, tigerdata, turso}, offer branching as a first-class primitive. Branching is now a key aspect of modern database workloads~\cite{pavlo2025} and is used heavily in practice~\cite{dolt-branch-stats}.

The main driver behind database branching is AI agents. Agents improve task outcomes by exploring: they try an action, observe effects, and backtrack or try alternatives in parallel~\cite{xu-exploration, liu-agentfirst}. When the task's state lives in a database, each exploration step needs its own copy of that state, which a branch provides. Agents use branches in many scenarios, including reinforcement learning (RL)~\cite{awm, birdrl}, coding~\cite{databricks-agentic-sdlc}, what-if analysis~\cite{liu-agentfirst, ketteq}, and others~\cite{gptuner, lambdatune}. In all these scenarios, agents follow the same pattern: they create a branch, make changes, evaluate results, and discard the branch. 

Agentic workloads demand three performance properties from a branchable database. First, {\em scalability}: since agents run hundreds of branches concurrently, the database must scale to many branches and ensure that branches do not slow one another down. Second, {\em low access latency}: since agents act on a branch through many reads and writes, the database must serve each of them with low latency. Third, {\em low branching latency}: since agents create a branch for every step and cannot easily amortize the branch-creation cost over a branch's often short lifetime, the database must create branches quickly.

Unfortunately, existing branchable databases provide only two of these properties and sacrifice the third (\sref{sec-analysis}). Their designs fall into three categories. \shareeverythingname\ systems such as Dolt~\cite{dolt} run all branches on a single machine, where the branches share data. As a result, branching and accesses are fast, but the branches contend for the machine's resources, limiting scalability. \sharestoragename\ systems like Neon~\cite{neon} scale by running branches on separate compute instances atop shared, disaggregated storage. However, accesses to the shared data cross the network, making them slow. Finally, \sharenothingname\ systems create each branch by copying the entire database onto another machine~\cite{awm, cuasandbox}. They scale and access data locally, but copying makes branch creation slow.

These sacrifices are not a mere result of particular design choices but rather reflect a fundamental trade-off that we call the \conjname\ trade-off (\sref{sec-conj}): {\em a branchable database cannot simultaneously optimize for \textbf{L}ow-latency \textbf{A}ccess, low \textbf{B}ranching latency, and \textbf{S}calability; optimizing any two beyond a certain point degrades or compromises the third.}

The trade-off arises because the properties place conflicting requirements on where the data resides relative to the compute. Scalability requires branches to run on many machines; low-latency access requires the data to be local to each branch's machine; and low branching latency requires a branch to share its parent's data rather than copy it. However, a shared copy can be local to only one machine. Thus, once the branches outgrow a single machine, the data cannot be both shared by all branches and local to each of them. 

Current designs pick extreme points in this trade-off space: \shareeverythingname\ sacrifices scalability, \sharestoragename\ gives up low access latency, and \sharenothingname\ forgoes fast branching. While the \conjname\ trade-off rules out a design that excels at all three properties at once, it does {\em not} preclude one that pays a small cost in each. This paper thus asks: is there a better point in the \conjname\ space, one that balances the three properties well instead of heavily sacrificing one?

We observe that {\em CXL shared memory} can enable such a point (\sref{sec-keyideas}). CXL lets a group of hosts, called a {pod}, map the same memory device and access it with CPU loads and stores~\cite{cxl30, cxl31, pasha, cxlchallenges, lupin}. CXL thus relaxes the constraint underlying the \conjname\ trade-off: data in CXL memory is shared by all hosts in a pod, yet it is close to each one of them. A database that keeps data in CXL memory can therefore spread branches across hosts, access data without crossing the network, and create a branch without copying data. Critically, CXL does {\em not} eliminate the trade-off; rather, it pays a small cost in each property. Branches are limited to a pod, which today has about 16 hosts~\cite{pond, tigon, cxlalloc}. However, such a pod has hundreds of cores~\cite{pasha, memdisagg} and can thus run the hundreds of branches that agentic workloads need. Similarly, CXL memory is about 2--4$\times$ slower than local DRAM~\cite{demyst, cxlperf, cxlexplore}, which adds to both access and branching latency, but it is one to two orders of magnitude faster than network access.

CXL shared memory, however, poses a key challenge: it is not cache coherent across hosts~\cite{oasis, octopus, borges}. A host's update may sit in its CPU caches, invisible to others, and a host may read a stale value from its own caches. Existing systems~\cite{tigon, megalon, prism} thus enforce coherence in software, costing a check or a cache flush upon access to shared data. Our insight is that the way branches share data makes this per-access cost unnecessary (\sref{sec-coherence}). At any time, data is either shared across branches or private to one branch, and only private data is modified in place; a branch that updates shared data writes a private copy instead. Shared data never changes, so no host can hold a stale copy. Private data is accessed by only one host, whose own caches are coherent. Coherence thus matters only when private data becomes shared, i.e., when a branch is created. We call this idea {\em branch-point coherence}: the parent's host flushes its caches at branch creation, and reads and updates thereafter incur no coherence checks or flushes.

Based on these ideas, we build \sysname, a branchable database atop CXL memory (\sref{sec-designimpl}). To run unmodified applications and agents, \sysname\ is Postgres-compatible.
A straightforward way to build \sysname\ is to retain Postgres' page-based engine and treat CXL memory as shared storage. However, CXL memory has limited capacity and bandwidth, and operating on whole pages
wastes both. 
Such a design thus stops scaling well before the pod runs out of cores. More broadly, CXL offers an opportunity for a better \conjname\ point but does {\em not} guarantee one. \sysname\ thus follows a guiding principle: every design decision must account for CXL's characteristics to move the system towards a better point in the \conjname\ space.

\sysname\ makes three design choices that follow this principle. First, \sysname\ uses {\em direct row-granular access}: a branch reads and writes rows directly in CXL memory, and an update copies only the row. This conserves CXL's bandwidth and capacity, letting \sysname\ scale to many branches. Second, \sysname\ realizes branch-point coherence, which keeps accesses fast: the parent's host flushes its caches and the child's host invalidates its own only at a branch point. Third, \sysname\ lowers branching latency by reducing this coherence work with two techniques. {\em Lazy coherence} overlaps parent flush and child invalidation and defers the rest to the child's first accesses. {\em Burst branching} amortizes this work when agents spawn many branches by creating all of them at a single branch point.

Our experiments (\sref{sec-eval}) show that \sysname\ improves the property that each existing design sacrifices. \sysname\ creates a branch 19.6$\times$ faster than \pgcopyname, a \sharenothingname\ system. Its accesses are 5.1--14.3$\times$ faster than Neon's. \sysname\ also scales: as the number of branches grows, its access latency stays flat, whereas \shareeverythingname\ systems become 6.3--95$\times$ slower than \sysname. Branch-point coherence avoids the 5.6--29.8$\times$ slowdown of per-access coherence. Lazy coherence and burst branching lower branching latency by 1.4$\times$ and 6.6$\times$, respectively. 
Finally, on an RL workload, \sysname\ completes a training step 1.5--16.9$\times$ faster than existing databases.

\vspace{0.03in}
\noindent
\textbf{Contributions.} This paper makes three contributions.
\begin{itemize}[noitemsep,nolistsep,topsep=0pt,parsep=0pt,partopsep=0pt,leftmargin=*]
  \setlength\itemsep{0em}
  \item We identify the \conjname\ trade-off among scalability, low-latency access, and branching latency in branchable databases, and show that existing designs optimize two of these properties and heavily sacrifice the third.
  \item We show that CXL shared memory enables a better point in the \conjname\ space. To address its lack of cache coherence, we introduce branch-point coherence, which exploits how branches share data to enforce coherence only when a branch is created, so accesses incur no coherence overhead.
  \item We design \sysname, the first branchable database atop CXL. \sysname\ uses novel techniques to realize a better \conjname\ point.
\end{itemize}

\section{Background and Motivation} 
\label{sec-mot}

We describe branchable databases and the agentic workloads that drive their adoption. We then analyze existing branchable databases and explain the \conjname\ trade-off. 

\subsection{Branchable Databases}
\label{sec-bdb}

An emerging class of branchable databases lets applications create branches of a database, experiment on the branches, and discard them~\cite{branchbench, dolt, neon, lakebase, xata, turso, tigerdata}. Each branch is a logically separate copy of the database that evolves independently: its writes do not affect its parent or other branches.

Existing database primitives do not provide such branches~\cite{branchbench}. MVCC provides snapshots, but commits change the shared database, not a private branch~\cite{pg-transaction-isolation}. Savepoints and nested transactions isolate changes within a transaction, but rollback discards them and commit exposes them to the parent~\cite{pg-rollbackto, moss-nested-recovery}. A branch, in contrast, commits many transactions yet isolates them from its parent and other branches. Many recent databases, including Neon~\cite{neon}, Dolt~\cite{dolt}, Lakebase~\cite{lakebase}, Tiger Data~\cite{tigerdata}, and others~\cite{xata, turso}, thus offer first-class branching, and it is heavily used: Dolt reports that users maintain thousands of branches of a database~\cite{dolt-branch-stats}.

The main catalyst for database branching is LLM-powered AI agents~\cite{pavlo2025}. Agents accomplish tasks by exploring: they try an action, observe its effect, and backtrack or try alternatives in parallel~\cite{xu-exploration, liu-agentfirst}. When a task involves a database, exploration changes database state, so each path needs its own database copy, which a branch provides. On Neon, agents create 20$\times$ more branches than humans~\cite{liu-agentfirst}. Below are representative scenarios in which agents use database branches.

\noindent
\textbf{Reinforcement Learning (RL).} Agents are trained with RL on tasks whose state resides in a database, which the agent updates either through an application~\cite{awm, loop} or directly with queries~\cite{birdrl}. Each rollout modifies the database state and thus needs its own copy
~\cite{awm, birdrl}. Training runs many rollouts concurrently: for example, GRPO~\cite{grpo} and Agent World Model~\cite{awm} launch thousands of rollout environments per training step, each with its own database copy. Full copies are expensive~\cite{cuasandbox}: environment startup blocks rollout collection~\cite{awm}, and creation and tear-down can cost more than LLM inference~\cite{agentfly}. With branching, each rollout instead runs on a branch of the initial state, discarded when the rollout ends.

\noindent
\textbf{Software Engineering.} Coding agents build applications and test them against a database~\cite{databricks-agentic-sdlc, databricksblog2, databricksblog3}, changing its schema and rows. After a failed test, an agent must undo its database changes; on a branch, it discards the branch. Tests themselves modify the database, so each test needs its own copy~\cite{dolt-testcontainers}. Further, dozens of agents work in parallel~\cite{databricks-agentic-sdlc, dolt-three-pillars}.
Thus, each agent and each of its tests needs its own branch.

\noindent
\textbf{What-if Analysis.} Agents answer decision questions by applying hypothetical changes to the data and observing the result~\cite{liu-agentfirst, stonebraker-hypothetical, heraclitus}. For example, to re-crew a flight, an agent evaluates many hypothetical transactions~\cite{liu-agentfirst}; with branching, each commits on its own branch. Similarly, in supply-chain planning, agents maintain hundreds of scenarios, each on a branch, where they can evaluate different parameters~\cite{ketteq,kinaxis-db}.

Agents similarly use database branches in other scenarios, like knob tuning~\cite{gptuner, lambdatune, perfevolve}, index tuning~\cite{llmia}, and data curation~\cite{cocoon, autodcworkflow, bendinelli, branchbench}.

\noindent
\textbf{Workload Pattern.} Across all these scenarios, agents follow a similar pattern: they create a database branch, make changes on it, evaluate the result, and discard the branch.
Agents thus create branches at a high rate and run many at once, and many of them are short-lived.
Databases that serve agents must therefore support this pattern well, which we analyze next.

\subsection{Analyzing Existing Branchable Databases}
\label{sec-analysis}
\begin{figure*}[t]
    \centering
    \begin{minipage}[t]{178bp}
      \centering
    \includegraphics{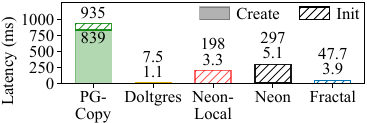}%
    \vspace{-0.03in}
    \rcaption{fig-moti-create-low}{Branch creation latency}{}
    \end{minipage}%
    \hspace{0.05in}%
    \rule[-0.46cm]{0.15mm}{2.54cm}%
    \hspace{0.05in}%
    \begin{minipage}[t]{316bp}
      \centering
    \includegraphics{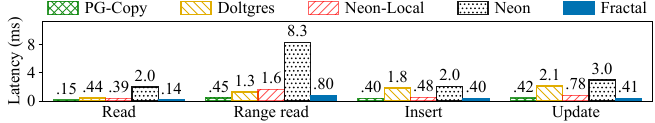}%
    \vspace{-0.03in}
    \rcaption{fig-moti-ops-low}{Data access latency}{}
    \end{minipage}
    \vspace{-0.30in}
\end{figure*}

\begin{figure*}[t]
    \centering
    \begin{minipage}[t]{294bp}
      \centering
    \includegraphics{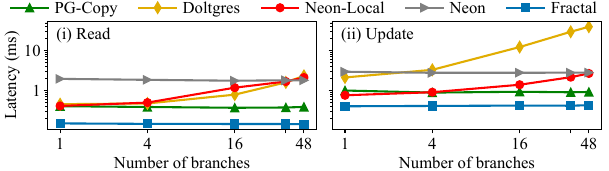}%
    \vspace{-0.03in}
    \rcaption{fig-moti-scaling}{Scalability: Number of branches vs.\ access latency}{}
    \end{minipage}%
    \hfill%
    \rule[-0.46cm]{0.15mm}{3.17cm}%
    \hfill%
    \begin{minipage}[t]{200.5bp}
      \centering
    \includegraphics[scale=0.3163]{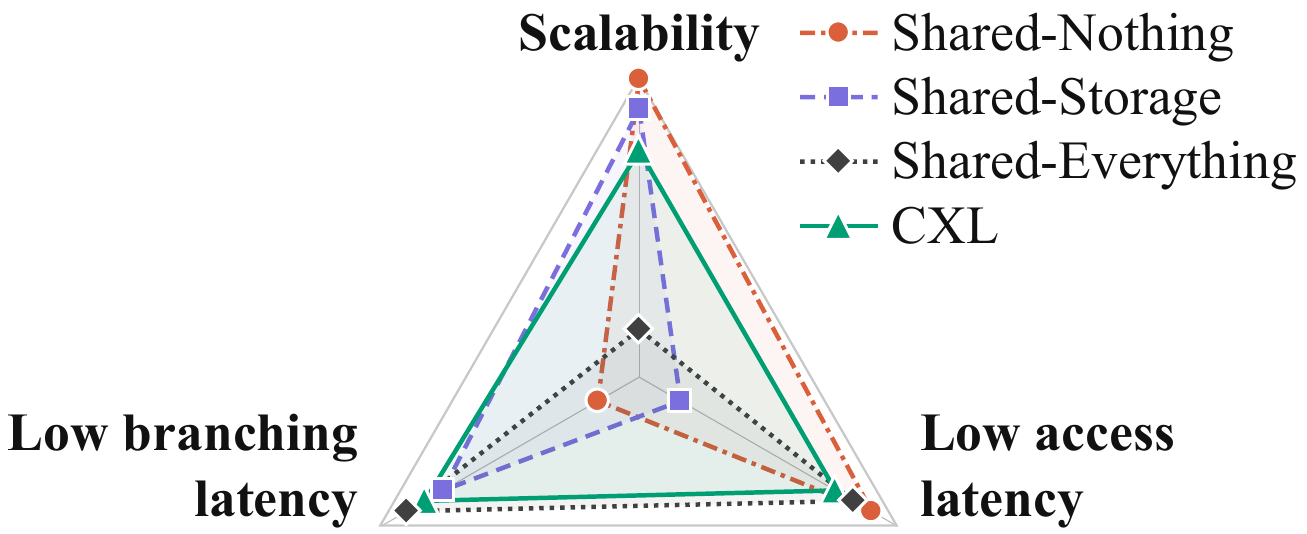}%
    \vspace{-0.03in}
    \rcaption{fig-conjecture}{The \conjname\ Trade-off}{}
    \end{minipage}
\end{figure*}

The above workload pattern from all agentic use cases demands three key performance properties from a branchable database.
We use RL rollouts to motivate each property.

\noindent
\textbf{Scalability.} Scalability is the ability to run many branches at once without the branches slowing one another down.
Agents run hundreds of branches concurrently; for example, all the rollouts of an RL training step run together~\cite{awm}.
If branches interfere, rollouts slow down as their number grows.

\noindent
\textbf{Low Access Latency.} Access latency is the latency of reads and writes on a branch.
Agents act on a branch through many reads and writes, which require low latency~\cite{alloydb-agentic} because it is paid at every step. In RL, every rollout step reads and mutates its branch, so slow access slows every step of every rollout.

\noindent
\textbf{Low Branching Latency.} Branching latency is the time to create a branch and make it ready to serve database operations.
Agents need low branching latency since they create a branch for every task and cannot easily amortize its creation cost over its often short lifetime. A single RL step, for example, launches several hundreds of rollouts, and rollout collection blocks until the branches are ready~\cite{awm}.

We evaluate widely used branchable databases on these properties. Their designs fall into three categories: \shareeverythingname, \sharestoragename, and \sharenothingname. A \shareeverythingname\ system runs all branches on a single machine, where they share data and metadata; Dolt~\cite{dolt} adopts this design. A \sharestoragename\ system shares storage across branches and disaggregates it from compute to scale out; production systems, like Neon~\cite{neon}, Lakebase~\cite{lakebase}, and others~\cite{xata, turso}, follow this design. A \sharenothingname\ system creates each branch as a full database copy on another machine, so the parent and the child share no data. Real branchable databases seldom use this design, but it is how branching is realized on databases that lack native branching. Although \shareeverythingname\ and \sharestoragename\ systems differ in where the shared data resides, they share it the same way: branches share a single immutable copy, and a branch updates it out of place, where only that branch sees it. For example, Dolt writes new chunks into its content-addressed tree, and Neon appends changes to its storage layer. Thus, the shared copy stays intact, and a branch's writes remain private.

\noindent
\textbf{Setup.} For \shareeverythingname, we measure Dolt (specifically, its Postgres-compatible version Doltgres), which uses content-addressed trees to realize branches on a single machine. For \sharestoragename, we measure Neon, a popular Postgres-based database that creates a branch by attaching a compute instance to an append-only storage layer; the other branchable \sharestoragename\ systems are not open source, so we measure only Neon. For \sharenothingname, we measure \pgcopyname, a baseline that copies the Postgres database to another machine. 

Doltgres is \shareeverythingname\ and thus runs on one machine. We self-host Neon on a 16-node cluster; eight nodes run the storage layer, and each compute node's local cache holds $\sim$30\% of the data. We run \pgcopyname\ on the same cluster. We also build \neonlocalname, a version of Neon which runs its compute and storage services on one machine and replaces network calls with IPC. \neonlocalname\ is thus a second \shareeverythingname\ system: like Dolt, its branches share one machine, but without Dolt's content-addressed tree structures. It lets us separate the cost of sharing a machine from the cost of Dolt's internals. \S\ref{sec-eval} provides more details on the setup. We create and run a benchmark inspired by BranchBench~\cite{branchbench}. 

\noindent
\textbf{Branching Latency.} We first measure the time to create a branch. Figure~\ref{fig-moti-create-low} splits the time into creating the branch (Create) and initializing it for its first operation (Init). The three systems that share data create a branch quickly, because creation is a metadata operation: Doltgres only adds metadata to its tree, and Neon and \neonlocalname\ create a new timeline over shared storage. Doltgres' branch is ready in 7.5\,ms. \neonlocalname\ creates a branch in 3.3\,ms, but incurs a fixed Postgres startup time of $\sim$200\,ms. Neon's creation is slightly slower because it contacts the remote disaggregated storage layer, and its startup takes $\sim$290\,ms. \pgcopyname, in contrast, is $\sim$125$\times$ slower than Doltgres because it copies the entire database, and critically, its branching latency grows with database size. Overall, branching is fast when branches share data rather than copy it; where the shared data resides (remote vs. local storage) matters less, and the rest is a fixed startup cost.

\noindent
\textbf{Access Latency.} We next measure read and write latency on a branch.
In Figure~\ref{fig-moti-ops-low}, \pgcopyname\ and \neonlocalname\ are similarly fast for reads, inserts, and updates, and \pgcopyname\ is faster for range reads. Both access data on the same machine: a \pgcopyname\ branch has a local copy, and IPC adds minor overhead to \neonlocalname.
Doltgres, the other \shareeverythingname\ system, is comparable to \neonlocalname\ for reads but slower for updates. We found this overhead to arise from contention on its content-addressed tree.
Neon, in contrast, is up to 6.6$\times$ slower than \shareeverythingname\ because, as a \sharestoragename\ system, it must fetch data over the network when a read misses its local cache and send every write to the storage layer.
Overall, access latency is dominated by how close the data is to the compute.

\noindent
\textbf{Scalability.} To evaluate scalability, we measure access latency as the number of branches grows. Every branch serves one client, and all clients issue the same operation: reads in Figure~\ref{fig-moti-scaling}(i) and updates in~\ref{fig-moti-scaling}(ii).
As shown, the access latency of the \sharenothingname\ and \sharestoragename\ systems, \pgcopyname\ and Neon, stays flat as branches are added, because they isolate the branches from each other by spreading them across machines.
In contrast, the \shareeverythingname\ systems do not scale. From 1 to 48 branches, the read latency of both Doltgres and \neonlocalname\ grows by 5.2$\times$ and exceeds even that of Neon, which fetches data over the network. Their update latency grows by 19$\times$ and 3.6$\times$, respectively.
\neonlocalname\ slows down as its branches contend for the machine's resources. 
A larger machine would serve more branches but cannot remove the fundamental limit: enough branches eventually saturate any single machine.
Doltgres' updates degrade more, to 15$\times$ slower than \neonlocalname\ at 48 branches, because its branches additionally contend on Dolt's tree structure.

\subsection{The \conjname\ Trade-off}
\label{sec-conj}
The observations in \S\ref{sec-analysis} reveal a fundamental trade-off among the three properties.
We call this the \conjname\ trade-off, for {\em \underline{L}ow-latency \underline{A}ccess, \underline{B}ranching latency, and \underline{S}calability}.

\graybox{\textbf{The \conjname\ Trade-off.} A branchable database cannot simultaneously optimize for scalability, low-latency access, and low branching latency; optimizing any two beyond a certain point degrades or compromises the third.}

The trade-off arises because the three properties place conflicting requirements on where the data resides relative to the compute. Scalability requires branches to run on many compute instances, ideally with no upper limit. Low-latency access requires the data to be close to the branch's compute, ideally local to it. Low branching latency requires a new branch to share its parent's data rather than copy it. However, a shared copy can be local to only one machine. Thus, once branches outgrow a single machine, the data cannot be both shared by all branches and local to each of them. A design must then pay in at least one of three ways: keep all branches on the machine that holds the data, which limits scalability; access the shared data from other machines, which makes accesses cross the network; or copy the data, which slows branch creation, proportional to the database size. Unfortunately, as Figure~\ref{fig-conjecture} illustrates, the designs of existing systems optimize two properties at a heavy cost to the third: poor scalability for \shareeverythingname, high access latency for \sharestoragename, and high branching latency for \sharenothingname.

It may seem that a \sharestoragename\ system could bring the data closer by giving each compute instance a large local cache~\cite{lakebase, socrates, alloydb-agentic}. However, a cache does not help much for two reasons. First, a cache serves only reads. A write must still reach remote storage because it holds the only durable copy, which the branch's future children share. Second, agentic branches are often too short-lived to benefit from a cache. For instance, Lakebase instances are active only for seconds~\cite{lakebase}, and some rollout branches live only milliseconds~\cite{branchbench}. Each such branch starts with a cold cache~\cite{branchbench, lakebase, neon-lifecycle} and warming up can take minutes~\cite{lakebase-prewarm}, far longer than these branches live. We found that in Neon, even with a cache large enough to hold the entire table, a new branch issuing random point reads needs 4.5 minutes to cache 95\% of a 1\,GB table. Pre-warming at branch creation does not help either: it copies the data, moving the cost back to branching latency. A cache does help for the internal nodes of the database index as every operation traverses them. However, accesses eventually touch leaf rows that are unlikely to be cached, which requires crossing the network~\cite{lakebase}. Overall, a cache does not help short-lived branches much: writes and most reads still cross the network.

\subsection{The Need for All Three Properties Together}
\label{sec-need}
A branchable database cannot afford to give up any of the three properties for two reasons.
First, a single scenario can demand all three. For example, RL runs hundreds of rollouts concurrently~\cite{awm, birdrl}, reads and writes each branch at every step~\cite{awm, birdrl}, and creates a short-lived branch per rollout in every step~\cite{awm}. Giving up any one thus slows every training step. Second, even if one scenario can forgo a property, it may share the database with scenarios that cannot. Unfortunately, each existing design makes a poor trade-off: it optimizes two properties and heavily sacrifices the third. The \conjname\ trade-off does {\em not} force such an extreme: it only rules out a design that is best at all three properties, not one that pays a small cost in each. We thus ask: is there a better \conjname\ point that balances the properties instead of heavily sacrificing one?

\section{CXL: A Better Point in \conjname\ Space}
\label{sec-keyideas}

We now argue that CXL shared memory offers a better point in the \conjname\ space than existing branchable database designs. 

\subsection{CXL Shared Memory: A Primer}
\label{sec-primer}

CXL is an interconnect standard built atop PCIe that lets processors access memory on an external device using loads and stores~\cite{cxl30, cxl31}. While early specifications (e.g., CXL 1.1) target memory expansion for a single host~\cite{pond, demyst}, CXL 3.0 allows {\em multiple hosts} to map the same CXL memory into their address spaces and access it concurrently~\cite{cxl30, pasha, lupin, megalon}. Such a collection of hosts with CXL shared memory is called a CXL pod~\cite{pasha, cxlchallenges, lupin}. Because hosts access CXL memory without a network stack or an I/O, although CXL memory is a few times slower than a host's local memory~\cite{pond, demyst}, it is far faster than accessing data over the network.

\subsection{CXL: A Good Point in \conjname\ Space?}
\label{sec-idea}

The crux of the \conjname\ trade-off is that once the branches outgrow a single machine, a single copy of the data cannot be shared by all branches yet be local to each of them. We observe that CXL shared memory relaxes this constraint: data in CXL memory is shared across the hosts in a pod and close to each of them (albeit not local). Our idea is thus to enable database branching by sharing data in CXL memory. Such a branchable database can balance all three properties. First, the database scales beyond one machine because its branches spread across the hosts in the pod. Second, access latency is low: data is close to each branch, so no access crosses the network. Unlike a local cache, this benefit applies to writes as well as reads and requires no warm-up: the data is close to a branch from its first access, however short-lived it is. Finally, branching latency is low because a new branch shares its parent's data in CXL rather than copying it.

This does {\em not} mean that CXL eliminates the \conjname\ trade-off; rather, it compromises {\em a little on all three properties}. We argue, however, that each compromise is small enough for CXL to achieve a better point in the \conjname\ space (Figure~\ref{fig-conjecture}).

At first glance, the biggest compromise is on scalability. CXL does not scale as far as \sharenothingname\ and \sharestoragename, which can scale almost indefinitely given abundant cloud resources; CXL limits branches to a pod, which today practically supports about 16 hosts~\cite{pond, tigon, cxlalloc}. However, we believe this is a small cost to pay for two reasons. First, a pod of this size suffices for almost all scenarios where agents use database branches today (\S\ref{sec-bdb}). With 16 hosts, a pod has hundreds of cores~\cite{pasha, memdisagg}, an order of magnitude more than one machine, and can thus run many more branches. This is enough for our target scenarios: an RL training step launches about a thousand rollouts~\cite{awm}, planners maintain hundreds of what-if scenarios~\cite{ketteq}, and dozens to hundreds of coding agents run in parallel~\cite{databricks-agentic-sdlc, dolt-three-pillars}. Second, the pod size is not a fundamental limit, and we expect pods to grow. Recent work, for example, builds pods of dozens of hosts without the cost and latency of CXL switches~\cite{octopus}.

CXL also compromises on branching and access latency because CXL memory is slower than local DRAM. Its branching latency is higher than that of \shareeverythingname, where creating a branch operates on data in local DRAM. Its access latency is higher than that of \sharenothingname, where each branch accesses its own copy in local DRAM. However, the latency cost is small. CXL devices have about 2--4$\times$ the access latency of local DRAM~\cite{demyst, cxlperf, cxlexplore}, but a database operation does far more than access memory, so this gap is a small fraction of the operation's latency (\S\ref{sec-eval}). CXL access latency (200--400\,ns) is still one to two orders of magnitude lower than a network round trip (several tens of $\mu$s).

\noindent
\textbf{Why not RDMA?} Like CXL, RDMA is a memory-disaggregation technique~\cite{memdisagg} that lets multiple hosts access data in remote memory~\cite{gam}. However, an RDMA access is an I/O operation that crosses the network, not a CPU load or store~\cite{megalon, tigon}; even a small RDMA read takes a few microseconds~\cite{erpc}. As a result, accessing data over RDMA would add noticeable overhead to database operations~\cite{tigon}, leading to a heavier compromise on access latency than CXL.

\subsection{Exploiting Immutability for Cheap Coherence}
\label{sec-coherence}

CXL shared memory, however, poses a fundamental challenge: it does not provide cache coherence across hosts.
Although CXL 3.0 defines a mechanism for cross-host coherence~\cite{cxl30}, no existing CXL device supports it~\cite{oasis, octopus, borges}, and given its cost and complexity, it is unlikely to be widely supported~\cite{cxlalloc, octopus}. We thus assume that no part of CXL memory is coherent across hosts. Without coherence, a host's write may remain in its CPU caches, invisible to other hosts, and a host may read a stale value from its caches after another host updates the data~\cite{megalon, oasis, borges}. Any system that shares data in CXL memory must address this problem.

Recent systems~\cite{tigon, megalon, prism} thus provide coherence in software: a host flushes its cache lines after every write and, before every read, checks whether its cached copy is stale and flushes it if so. This approach is expensive, as every access to shared data pays for a check or a flush. Further, these systems assume a small region of CXL memory that the hardware keeps coherent to hold the metadata for these checks~\cite{tigon, megalon, prism}. Current hardware provides no such region~\cite{octopus, borges}; without it, software coherence would be costlier still. 

It may seem that a database atop CXL cannot avoid these costs. However, we realize that database branches share data only in specific ways, which lets us avoid the per-access cost of software coherence {\em entirely}.
As in \shareeverythingname\ and \sharestoragename\ systems, any branchable database that shares data across branches must keep the shared data immutable and apply updates out of place.
A branchable database atop CXL is no exception.
When a branch is created, its parent's state becomes immutable in CXL so that it can be shared by parent and the new branch, which may run on different hosts.
Either branch then applies its updates out of place, e.g., using copy-on-write (CoW), because they must be invisible to other branches.
The new copy is hereafter private to that branch, which then updates it in place.
The same steps repeat when a branch is itself branched: its private data becomes shared with the new branch and is thereafter immutable.

Thus, at any time, data is either shared by multiple branches or private to a single branch, and only private data is updated in place.
Neither kind requires coherence across hosts.
Shared data is never updated, so a host cannot read a stale copy of it.
A branch's private data is accessed only by the host that runs the branch, and a single host's CPU caches are coherent even for CXL memory.
Coherence thus needs to be enforced only when private data becomes shared, i.e., at branch creation, which we call the {\em branch point}.
At the branch point, the parent's private data is flushed from the CPU caches to CXL memory so that the new branch can read it correctly from another host.
We call this idea {\em branch-point coherence}: cache flushes are required only at branch points, while accesses incur no coherence checks and updates incur no flushes.

\section{\sysnamebig\ Design} 
\label{sec-designimpl}

We now present \sysname, a branchable database atop CXL. We explain its rationale, guiding principle, and then its design.  

\subsection{Design Rationale and Guiding Principle}
\label{sec-rationale}

\sysname\ aims to support existing applications and agents unmodified; a key enabler for this is Postgres compatibility~\cite{postgres}. Postgres has become the de facto interface~\cite{pavlo2025, pavlo2024, so-survey-2026}: most developers and agents target its SQL dialect and wire protocol~\cite{neon-arch-decisions, lakebase}. Thus, many databases~\cite{alloydb-storage, aurora-dsql}, including branchable ones~\cite{neon-arch, lakebase, tigerdata}, keep the upper half of Postgres (e.g., parser and planner) and innovate only in the lower half (e.g., storage). \sysname\ also adopts this approach.

\paragraph{Why not a simple port?} How should Postgres' lower half change for CXL?
The simplest way is to follow a \sharestoragename\ system like Neon. Neon keeps the page-based engine of Postgres, including its buffer pool, and replaces only its storage with a shared storage layer that all branches access~\cite{neon-arch, neon-storage, lakebase}.
A simple port could likewise keep the page-based engine and replace only the storage layer with CXL memory; we call this \cxlstoragename. Here, pages reside in CXL; a host copies a page into its buffer pool to access rows.
Out-of-place updates also operate on pages:
a branch copies an entire page on its first update to it~\cite{aurora-clone, tigerdata, branchbench}.
This port can still use branch-point coherence, with pages as the unit of sharing.

Unfortunately, \cxlstoragename\ falls short because it wastes two scarce resources of CXL: its capacity, which is fixed for a pod~\cite{cxlperf, pasha}, and its aggregate bandwidth, which the pod's hosts share~\cite{cxlfork}.
The waste arises because it operates on whole pages, yet a row is typically one to two orders of magnitude smaller than a page: rows are 10s to 100s of bytes~\cite{zippybench, linkbench, tpcc, tpch}, whereas a page is 8--16\,KB~\cite{pg-page-layout, innodb-page-size}.
Thus, reading a row copies a whole page out of CXL, and updating one eventually writes a whole page back.
Such access amplification consumes far more CXL bandwidth than the row requires, capping throughput.
Out-of-place updates amplify the cost further: a branch that updates one row holds a private copy of a whole page in CXL for its lifetime;
with many branches, such memory amplification quickly exhausts CXL's capacity.
Designs that store only deltas save memory but must pay reconstruction overhead on a read~\cite{neon-storage, lakebase}.
Thus, \cxlstoragename's throughput and the number of branches it can support stop growing before the pod runs out of cores.

\paragraph{Guiding Principle.}
CXL shared memory offers an opportunity for a better point in the \conjname\ space but does {\em not guarantee} one.
\cxlstoragename\ illustrates this point: it shares data across hosts via CXL, yet it sacrifices scalability by wasting CXL's limited bandwidth and capacity.
More broadly, a design oblivious to CXL's characteristics squanders the benefits that CXL offers.
\sysname\ thus follows a key principle: {\em every design decision must take CXL's characteristics into account to move the design towards a better point in the \conjname\ space}.

\subsection{\sysname\ Overview}
\label{sec-overview}

Figure~\ref{fig-arch-overview} shows \sysname's architecture: the hosts in a CXL pod and the CXL memory that they share. 
Each host runs many branches; each branch runs on one host, served by a Postgres instance that retains the upper half (wire protocol, planner, executor, and transaction manager). A {\em branch manager} handles branch creation and deletion and coordinates the hosts.
 
\sysname\ replaces the lower half of Postgres: CXL memory holds the indexes and rows of all branches.
Following our guiding principle, \sysname\ makes three design choices. First, to conserve CXL's limited bandwidth and capacity and thus scale, \sysname\ takes a {\em direct row-granular} approach: a branch reads and writes a row {\em directly} in CXL memory, and an update copies only the row. \sysname\ then introduces new data structures that let branches share unmodified rows while keeping their updates private (\sref{sec-row}). 
Second, to keep access latency low despite CXL's lack of coherence, \sysname\ realizes {\em branch-point coherence}: at a branch point, the parent's host flushes its caches and the child's host invalidates its own caches. Accesses thus incur no coherence checks or flushes (\sref{sec-bpc}). Third, to keep branching latency low, \sysname\ reduces the cost of coherence at branch points (\sref{sec-reduce}): {\em lazy coherence} defers part of the coherence work to the child's first accesses, and {\em burst branch creation} avoids repeating it when many branches are created at once. We explain these choices next.

\begin{figure}[t]
\centering
\includegraphics[width=0.8\columnwidth]{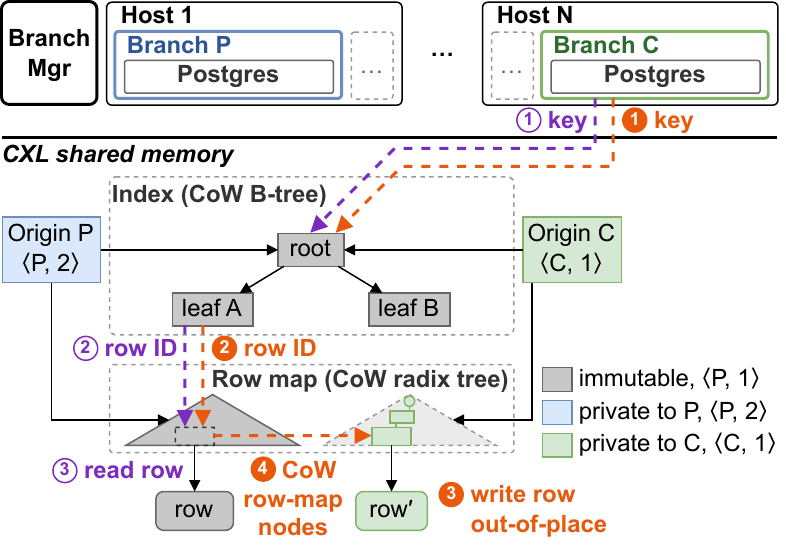}
\vspace{-0.05in}
\rcaption{fig-arch-overview}{\sysname\ Overview.}{\footnotesize A child C is created from a parent P. Gray objects carry the generation tag $\langle P, 1\rangle$, blue $\langle P, 2\rangle$, and green $\langle C, 1\rangle$. \rstep{1}--\rstep{3} show a read in C; \wstep{1}--\wstep{4} show a subsequent update of the same row in C.}
\end{figure}

\subsection{Direct Row-Granular Access across Branches}
\label{sec-row}

\sysname\ conserves CXL bandwidth and capacity with {\em direct row-granular access}: the row is the unit of both access and copy.
Because CXL memory is byte-addressable, a branch reads and writes a row {\em directly} in CXL using loads and stores, without first copying data into a local buffer pool.
Similarly, an update creates a new copy of only the row.
Thus, the bandwidth that an access consumes and the memory that a branch occupies are proportional to the rows that the branch accesses and updates. This lets \sysname\ scale to many more branches than a page-based design.

\paragraph{Row Map and Copy-on-Write (CoW).}
To locate a row, one could store a row's CXL address directly in the database index (typically a B-tree). When a branch updates a row, it would create a copy of the row at a new address. It would then also copy the nodes in the B-tree index to point to the new row. However, a table may have many indexes and all of them must be updated.
Instead, \sysname\ identifies each row by a \emph{row ID}, which the indexes map to. It then adds a \emph{row map}, a radix tree that maps a row ID to the row's CXL location.
Thus, when a branch copies a row upon an update, it copies and modifies the relevant nodes only in the row map and not the indexes. \sysname\ copies index nodes only when a branch inserts a row.

The branches, in essence, have their own logical copy of the indexes and the row map. Each branch has an \emph{origin} in CXL (Origins P and C in Figure~\ref{fig-arch-overview}), which points to the roots of its indexes and row map. To locate a row, a branch gets the row ID from its index and looks it up in its row map. A new branch copies only the parent's origin; it initially shares its parent's indexes and row map. When a branch copies a row and the relevant row-map nodes, the row ID leads to the new row copy in this branch and to the old one in others.

\paragraph{Generation Tags.}
A branch need not copy a node on every update.
Only when a branch writes to immutable shared data does it copy the data; after that, the copy is private to the branch, which can update it in place.
A branch must therefore differentiate immutable from private data on every write.

\sysname\ does so using \emph{generation tags}.
A generation tag $\langle b, g\rangle$ consists of a branch ID $b$ and a generation number $g$.
Each branch maintains its current generation tag in its origin: a new branch starts at generation 1, and its generation number advances whenever a child is created from it.
Each node of the index and the row map also carries a tag: the tag of the branch that created the node, as of the node's creation.
A branch can thus update a node in place only if the node's tag equals its own; otherwise, the node is immutable and must be copied first.
For example, in Figure~\ref{fig-arch-overview}, P created nodes tagged $\langle P, 1\rangle$ before C was created; since P's tag is now $\langle P, 2\rangle$, these nodes are immutable for P as well as C.
Advancing a branch's generation thus makes all its data immutable at once, without traversing or writing to the data. Thus, sharing can be tracked without shared reference counts, whose updates would require cross-host coherence.

\paragraph{Reads and Writes.} Figure~\ref{fig-arch-overview} shows a read (\rstep{1}--\rstep{3}) and a subsequent update (\wstep{1}--\wstep{4}) of the same row in branch C; the row was written by the parent P before C was created. To read the row, C first gets the row ID from the index (\rstep{1}), looks up its row map to get the row's address (\rstep{2}), and reads the row directly from CXL (\rstep{3}).
To update the row, C looks up the index (\wstep{1}) and row map (\wstep{2}) as in a read. It then writes a copy of the row to CXL (\wstep{3}).
The leaf of the row map that holds the row's address is immutable because its tag $\langle P, 1\rangle$ differs from C's tag $\langle C, 1\rangle$; C thus copies the leaf (green) and its path to the root of the row map, and points the copy to the new row (\wstep{4}).
A later read of this row in C reaches the new copy, while P still reaches the old copy through its own row map.

\subsection{Realizing Branch-Point Coherence}
\label{sec-bpc}

\sysname\ enforces coherence only at a branch point, when a branch's private data becomes shared and immutable. \sysname\ does so in two steps. First, the child must see all the data that the parent has at the branch point. Because the latest contents of this data may reside only in the CPU caches of the parent's host, this host flushes the parent's data from its caches to CXL memory. Second, the child must not read stale contents of this memory from the caches of its own host. Stale contents arise because hosts reuse memory: a host may free memory (e.g., when a branch is deleted) and later allocate it again, while another host that read the old contents still holds them in its caches. The child's host thus invalidates its caches before it starts the child branch. Subsequent accesses incur no flushes or coherence checks, keeping access latency low.

\paragraph{Branch Creation Steps.}
To create a branch, a client sends a request to the branch manager.
First, the manager contacts the parent.
The parent briefly blocks writes to CXL, advances its generation by creating a new origin tagged with the next generation number, and resumes writes.
Running transactions need not finish first; we describe what the child observes of them later (\sref{sec-mvcc}).
All the parent's data, including its old origin, is now immutable: the old origin preserves the parent's state at the branch point for the child, while the parent continues with the new one.
From this point on, a write of the parent to an existing object first copies the object.
Second, the parent's host flushes the parent's data to CXL and reports to the manager.
The flush can run after writes resume because later writes do not modify the immutable data.
Third, the manager selects a host for the child.
This host invalidates its CPU caches, creates the child's origin by copying the parent's old origin, gives it the child's generation tag, and starts a Postgres instance for the child.
Finally, the manager replies to the client.

\begin{figure}[t]
\centering
\includegraphics[scale=0.55]{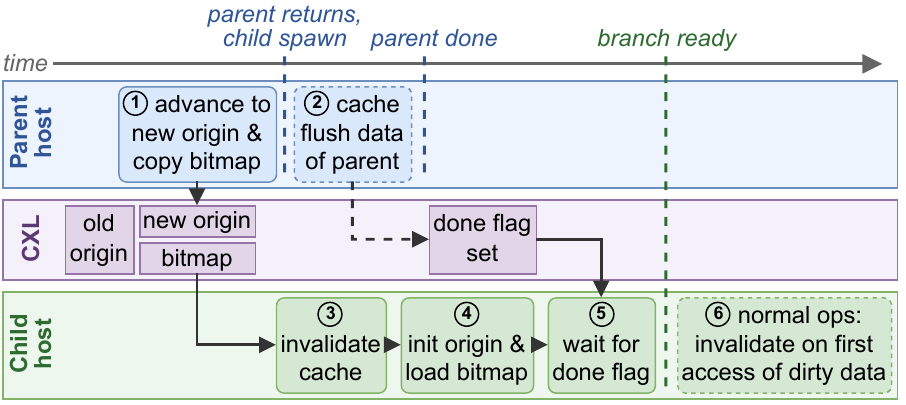}
\vspace{-0.1in}
\rcaption{fig-lazy}{Branch Creation with Lazy Coherence.}{}
\end{figure}

\subsection{Reducing the Cost of Branch-Point Coherence}
\label{sec-reduce}

Branch-point coherence frees accesses from the cost of coherence but concentrates it at the branch point: a flush on the parent's host followed by an invalidation on the child's host.
Together, these operations directly inflate branching latency. A design that pays this cost naively thus gives up part of the low branching latency that sharing data in CXL offers. \sysname\ reduces this cost with lazy coherence and burst branching.

\paragraph{Lazy Coherence.}\label{sec-lazy}
An obvious solution to reduce branching latency is to parallelize the parent flush and the child invalidation.
However, this alone is incorrect. 
If a cache line is modified in the caches of the parent's host, the child's host may invalidate its caches and then fetch it again before the parent's host writes it back; such a fetch without any explicit access by the child could occur due to hardware prefetching. The child's host then holds a stale copy of the cache line.

Our observation is that only a small part of the data that the child inherits is at risk: the data that the parent has modified and that has not been flushed yet.
\sysname\ exploits this observation with \emph{lazy coherence}, which has two parts.
First, the child's host starts to invalidate its caches without waiting for the parent's host flush to complete.
Second, the child invalidates the at-risk data once again after the parent's flush completes. However, it does so lazily, upon its first access to this data, which keeps this work off the path of branch creation.
Lazy coherence thus lowers branching latency at the cost of a check on the child's accesses to inherited data. This check, however, is cheap and temporary as we explain below.

Figure~\ref{fig-lazy} shows how \sysname\ creates a branch with lazy coherence.
To track the at-risk data, each branch maintains a \emph{dirty bitmap} in local memory with one bit per fixed-size CXL memory range, and it marks a range as dirty when it modifies data in the range.
As before, at the branch point, the parent advances to a new origin; in addition, it now writes its dirty bitmap to CXL memory (\cstep{1}), after which the parent resumes its normal operation. The child's host then invalidates its caches (\cstep{3}) while the parent's host flushes in parallel (\cstep{2}).
The parent sets a \emph{done flag} in CXL when its flush completes.
After \cstep{3}, the child's host creates the child's origin and loads the bitmap into its local memory (\cstep{4}). The child then waits for the parent to set the flag (\cstep{5})\footnote[2]{The child flushes the flag's cache line before reading it.}, which guarantees that its later invalidations of dirty ranges follow the flush. After this, the branch is ready, and the branch can start serving normal operations.
Thereafter, before the child accesses inherited data, it checks whether the dirty bitmap it loaded marks the range that holds the data.
If the bit is set, the child invalidates the range and clears the bit (\cstep{6}).
The check lasts only until the dirty ranges are invalidated: once the child has cleared all the bits, it accesses data without any check, as in \sref{sec-row}.
Thus, although lazy coherence adds a bitmap lookup, it is cheap because the bitmap is in local memory and invalidation occurs only on the first access to each dirty range.

\paragraph{Burst Branching.}\label{sec-batch} Some workloads create many branches of a parent at once. For example, an RL training step launches about a thousand rollouts from the same database state, and rollout collection is blocked until all their branches are ready. For such workloads, the branching latency that matters is that of the whole burst and not of a single branch. 

Unfortunately, creating branches one at a time repeats the coherence work for every branch. Most of this work is redundant: the children of a burst {\em can share a single branch point}. The children then inherit the same data of the parent, so a single flush makes this data visible to all of them. Further, once a host has invalidated its caches, no child that it runs can read a stale copy. Thus, all but the first flush and all but the first invalidation on each host are redundant. \sysname\ uses this idea to optimize creating branches in a burst.

A request specifies the number of branches to create, and \sysname\ creates all of them at a single branch point. The steps are those of Figure~\ref{fig-lazy}, with two differences. First, the parent does its part once for the whole burst: it blocks writes once, advances its generation once, and stores one dirty bitmap in CXL memory (\cstep{1}); its host then flushes the parent data once in the background and sets a single flag (\cstep{2}). Second, the manager assigns the children to hosts, and each of these hosts invalidates its caches once (\cstep{3}) before it starts the children. The remaining steps are unchanged and are performed by every child. With this, creating branches in a burst incurs one flush on the parent and one invalidation on each host that runs a child, all of which happen in parallel. 

\subsection{Isolation and Guarantees Under Failures}
\label{sec-mvcc}

\noindent
\textbf{Isolation within a Branch.}
\sysname\ does not change how the transactions within a branch are isolated from each other: it retains the transaction manager of Postgres (\sref{sec-overview}), which decides what each transaction observes and whether a transaction must wait or abort upon a conflicting update.
Transactions in a branch thus run under \emph{read committed} isolation, the default level of Postgres and the one that most applications run with.
\sysname\ also supports the stronger \emph{snapshot isolation} (which Postgres offers as repeatable read).

\noindent
\textbf{Isolation of a New Branch.}
After the branch point, the parent and the child are isolated from each other and do not observe each other's commits. However, what does the child observe of the running transactions on the parent at the branch point? \sysname\ ensures that a new branch starts from a {\em valid snapshot} of its parent, i.e., a state that a read-only transaction in the parent could observe under snapshot isolation.
To ensure this, the parent must advance its generation in a manner that is consistent with its transactions: the child must observe either all the updates of a transaction or none.
Postgres records the status of each transaction (e.g., committed) in a table called the \emph{commit log}, and a transaction observes an update only if the commit log marks the transaction that wrote the update as committed.
\sysname\ keeps the commit log of a branch in CXL memory, which the child inherits together with the data at the branch point. 
The child thus observes all the updates of every transaction that committed before the branch point, as a transaction is marked as committed only after the data is updated.
Conversely, the child observes no update of any other transaction: an update of a transaction that is still running at the branch point may be in the inherited data, but the inherited commit log does not mark this transaction as committed, so the child ignores it.

\paragraph{Failure Model.} Like prior systems for a CXL pod~\cite{tigon, megalon}, \sysname\ assumes a fail-stop model: a failure of any host or of the CXL memory causes the entire system to fail.
Tolerating partial failures within a pod~\cite{lupin} is orthogonal to our work.
CXL memory is volatile, so \sysname\ does not rely on it for durability.
Instead, as in Postgres, each branch writes a write-ahead log (WAL) to the local disk of its host, and a transaction commits only after its log records are durable.
Thus, the committed updates of every branch survive a failure.

\subsection{Implementation Details}
\label{sec-impl}

We implemented \sysname\ atop Postgres~17.11 in $\sim$50K LOC. We describe only the important details.

\noindent
\textbf{Local Memory.} \sysname\ uses local memory to offset CXL's higher latency. A branch caches the internal nodes of its indexes; these copies are clean, so nothing is written back at a branch point. A transaction buffers its updates locally and writes to CXL at commit, so an aborted transaction wastes no CXL memory or bandwidth. This buffer is an optimization; \sysname's isolation guarantees do not depend on it.

\noindent
\textbf{Concurrency Control.} Postgres locks a row by writing to the row's header. In \sysname, a row becomes immutable once it is shared with a child (\sref{sec-row}), so \sysname\ moves row locks out of the rows and into a per-branch table in local memory.

\noindent
\textbf{Memory Management.} Each host divides its CXL region into chunks, each owned by one branch; deleting a branch frees its chunks at once, with no reference counts or data traversal. A background worker reclaims a branch's row versions that no transaction can see; garbage in shared data is reclaimed once the children sharing it are deleted. Freed memory is reused only after its last possible reader finishes.

\noindent
\textbf{Coherence Checker.} Our testbed emulates CXL with memory that is cache coherent across hosts (\sref{sec-eval}), which masks a missing flush or invalidation. We thus built a checker that makes the hosts' caches incoherent. It gives each host a private copy of CXL memory that models the host's CPU caches, and it uses compiler instrumentation to intercept loads and stores. A cache line moves between a host's copy and CXL memory only when the host first accesses the line or explicitly flushes or invalidates it. The checker flags any access to a stale line. We ran \sysname's coherence mechanisms (\sref{sec-bpc}, \sref{sec-reduce}) under the checker and found no violations.

\noindent
\textbf{Use of AI Tools.} All ideas, arguments, designs, and analyses are solely ours. We used AI (coding agents) only to write code, under our direction. In this process, we first wrote a design specification before any code was written, the agents implemented it in small steps, and we made every decision that it left open.
\section{Evaluation}
\label{sec-eval}

Our evaluation answers the following questions.
\begin{itemize}[noitemsep,nolistsep,topsep=0pt,parsep=0pt,partopsep=0pt,leftmargin=*]
    \item How does \sysname's branching latency compare against existing branchable databases? (\S\ref{sec-eval-branching})
    \item How does \sysname's access latency compare against existing branchable databases? (\S\ref{sec-eval-access})
    \item How does \sysname's access latency change when the system scales to many branches? (\S\ref{sec-eval-scaling})
    \item How does flushing only at branch points compare against ensuring coherence on every access? (\S\ref{sec-eval-coherence})
    \item Does lazy coherence help lower branching latency? (\S\ref{sec-eval-lazy-flushing})
    \item How much does burst branch creation lower the latency of creating many branches at once? (\S\ref{sec-eval-batch-fork})
    \item How does making the row the unit of access and CoW improve performance over a page-based design? (\S\ref{sec-eval-row-page})
    \item Does \sysname\ perform well in real agentic workloads? (\S\ref{sec-eval-agentic})
\end{itemize}

\paragraph{Experimental Setup.} We use two testbeds.
The first is an emulated CXL pod that runs \sysname.
As CXL~3.0 devices are not commercially available yet, we emulate the pod on a four-socket Intel Xeon Gold 6418H server; each socket is a NUMA node with 24 physical cores and 64\,GB of DRAM.
Node~0's memory serves as the CXL memory, and nodes 1--3 serve as three hosts, each with its own cores and local memory.
A branch runs on one host, pinned to its own core.
We run up to 48 branches and leave the remaining cores to the clients, so that they are not the bottleneck.
Like prior work~\cite{amaro2023logical, megalon, prism}, to emulate CXL memory's higher latency, we lower node~0's uncore frequency from 2.4\,GHz to 800\,MHz.
Unlike real CXL memory, the emulated one is cache coherent across the hosts. 
\sysname\ nevertheless performs all its flushes and invalidations following our design, so our measurements include their cost.
The second is a cluster of 16 xl170 machines~\cite{cloudhardware} in CloudLab~\cite{RicciEide:login14}.
All machines run Ubuntu~22.04.

\paragraph{Baselines.}
We compare \sysname\ against the four systems of \S\ref{sec-analysis}: Doltgres and \neonlocalname\ (\shareeverythingname), Neon (\sharestoragename), and \pgcopyname\ (\sharenothingname).
Doltgres and \neonlocalname\ run on the four-socket server, restricted to 10 cores each, as many as a cluster machine has.
We restrict them because the server emulates a pod of several hosts, whereas a \shareeverythingname\ system runs all its branches on one machine; with all the server's cores, they would have the cores of several machines.
All their branches share these cores: Doltgres serves every branch from one server process, and \neonlocalname\ runs its storage services and one compute instance per branch on them.
As in \S\ref{sec-analysis}, \neonlocalname's services communicate over Unix domain sockets instead of TCP.

Neon and \pgcopyname\ spread their branches across the machines of the xl170 cluster.
Neon places its storage layer and its compute instances on disjoint sets of machines; each branch has its own compute instance, and the instances are spread across seven machines. In our setup, all 16 machines are connected via a single switch. However, in real deployments, the disaggregated storage service would be in a different availability zone, many switches away. To emulate such a setting, we delay the traffic between the storage and compute instances so that a round trip takes 1\,ms. 
\pgcopyname\ creates a branch as a new Postgres instance whose data directory is a full copy of its parent's; we place its branches round-robin across 13 machines, so every copy crosses the network. For a fair comparison, all systems, including \sysname, keep their data in memory, so that no read waits for the disk. Updates nevertheless remain durable since each system persists them to its log or journal on disk. We run \sysname\ with all its optimizations (e.g., lazy coherence) enabled.

\paragraph{Default parameters.}
We adopt the schema and terms of the CH-benCHmark~\cite{chbench}, similar to the BranchBench paper~\cite{branchbench}.
The number of warehouses $W$ determines the database size. Unless stated otherwise, we use $W=10$. This yields 5.1M rows, 1M of them in the \texttt{stock} table, which our operations access. The entire database, with all its tables and indexes, occupies about 1\,GB in Postgres.

\begin{figure*}[t]
    \centering
    \begin{minipage}[t]{2.45in}
      \centering
    \includegraphics[scale=0.37]{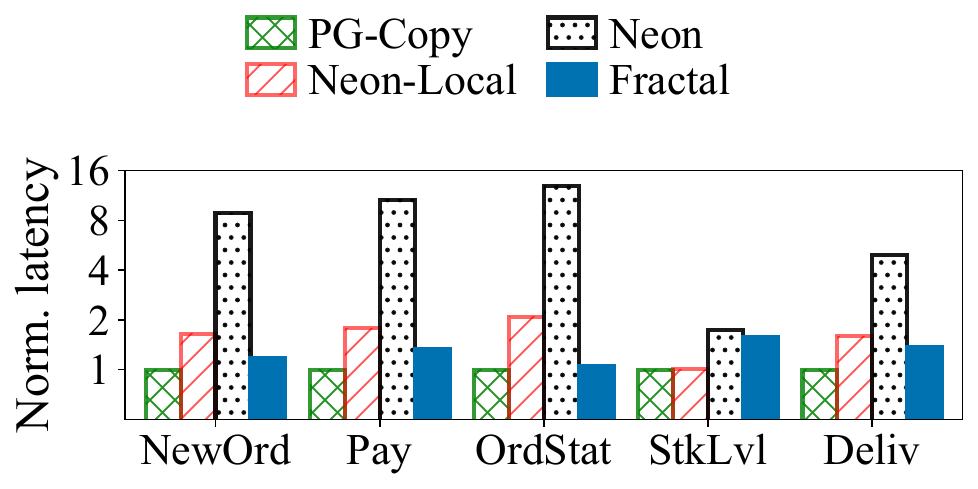}
    \vspace{-0.03in}
    \rcaption{fig-eval-tpcc}{TPC-C latency}{}
    \end{minipage}%
    \hfill%
    \rule[-0.46cm]{0.15mm}{3.30cm}%
    \hfill%
    \begin{minipage}[t]{1.86in}
      \centering
    \includegraphics[scale=0.37]{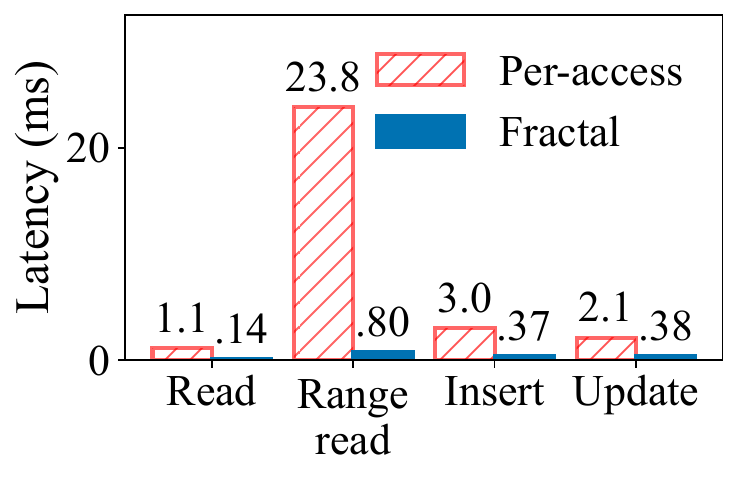}
    \vspace{-0.03in}
    \rcaption{fig-eval-q5}{Branch-point vs.\ per-access coherence}{}
    \end{minipage}%
    \hfill%
    \rule[-0.46cm]{0.15mm}{3.30cm}%
    \hfill%
    \begin{minipage}[t]{1.19in}
      \centering
    \includegraphics[scale=0.37]{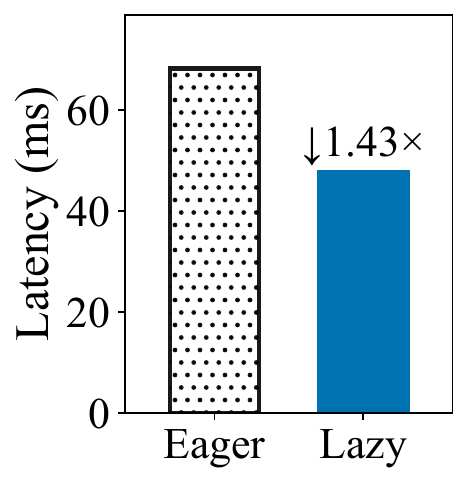}
    \vspace{-0.03in}
    \rcaption{fig-eval-q7}{Lazy coherence}{}
    \end{minipage}%
    \hfill%
    \rule[-0.46cm]{0.15mm}{3.30cm}%
    \hfill%
    \begin{minipage}[t]{1.37in}
      \centering
    \includegraphics[scale=0.37]{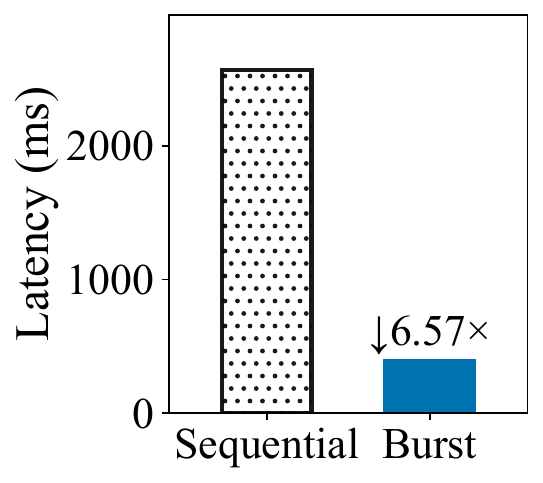}
    \vspace{-0.03in}
    \rcaption{fig-eval-q6}{Burst branch creation}{}
    \end{minipage}
\end{figure*}

\subsection{Branching Latency}
\label{sec-eval-branching}

We first measure \sysname's branching latency. This is the same experiment we showed earlier in Figure~\ref{fig-moti-create-low}; we now revisit it with \sysname\ included. Figure~\ref{fig-moti-create-low} shows the branching latency: the time from when the branch-creation request is issued to when clients can perform operations on the branch. The reported numbers are the mean of 10 consecutive branch creations.

As shown, \sysname\ creates a branch in 3.9\,ms, comparable to the other systems that share data (1.1--5.1\,ms). This is because creating a branch only copies the origin of the parent, regardless of the database size (\S\ref{sec-row}). \sysname's initialization takes 43.8\,ms (includes parent flush, child invalidation, and Postgres startup for the child), which is 4.4$\times$ and 6.6$\times$ shorter than the initialization of \neonlocalname\ and Neon, which also start Postgres instances for every child.
This is due to optimizations in our implementation that are not fundamental to \sysname's design (e.g., memory preallocation for the Postgres instance). Neon and \neonlocalname\ can also benefit from such optimizations to reduce initialization time.

Overall, \sysname's branching latency is low (47.7\,ms), which is 4.1$\times$, 6.2$\times$, and 19.6$\times$ lower than that of \neonlocalname, Neon, and \pgcopyname, respectively. Only Doltgres, which shares everything, is faster since a new branch needs no new compute instances. This design, however, hurts scaling (\S\ref{sec-eval-scaling}).

\subsection{Access Latency}
\label{sec-eval-access}

We next revisit the access latency experiment in Figure~\ref{fig-moti-ops-low} with \sysname. 
For a fair comparison, we measure \pgcopyname\ as a Postgres instance running on the same four-socket server that runs \sysname, so that both run on the same hardware.
As shown in Figure~\ref{fig-moti-ops-low}, \sysname's latency is similar to \pgcopyname\ for point reads, inserts, and updates, as it benefits from keeping data in CXL memory close to each branch. 
The exception is range reads, where it is 1.8$\times$ slower than \pgcopyname.
This is because \sysname's row-granular access (\S\ref{sec-row}) results in random accesses for the rows whereas \pgcopyname\ benefits from page locality. 
Even so, \sysname's range reads are 1.6$\times$ and 2.0$\times$ faster than those of Doltgres and \neonlocalname.
\sysname\ is up to 2.8$\times$ faster than \neonlocalname\ despite it benefiting from local access. This is because upon local buffer misses, it must fetch from the (local) storage service, whereas \sysname\ branches read directly from memory.
Compared to Neon, \sysname\ is 5.1$\times$--14.3$\times$ faster, by avoiding network access. 
Overall, \sysname's access latency is close to that of a \sharenothingname\ system, despite sharing data in CXL.

We also run the TPC-C benchmark~\cite{tpcc}. Figure~\ref{fig-eval-tpcc} shows the average latency of each of its five transaction types. We run a workload where a client runs on a branch and executes one transaction type. The latency is normalized to that of \pgcopyname. For four of the five types, \sysname's latency is within 1.05--1.38$\times$ of that of \pgcopyname, which is essentially local Postgres, and it is 1.2--2.0$\times$ lower than \neonlocalname's and 3.6--12.3$\times$ lower than Neon's. The exception is StkLvl (StockLevel), where \sysname\ is 1.6$\times$ slower than \pgcopyname\ and \neonlocalname. This is because StockLevel repeatedly scans and joins the same small set of rows; the page-based systems serve this set from a few hot pages in their local buffers, whereas \sysname\ locates every row of a scan through the row map.

\subsection{Scaling with the Number of Branches}
\label{sec-eval-scaling}

We next revisit the experiment in Figure~\ref{fig-moti-scaling}, which measures access latency while scaling the number of branches.
Every branch serves one client, and all clients issue the same operation at the same rate in all systems.
As shown in Figure~\ref{fig-moti-scaling}, both the read and update latencies of \sysname\ stay relatively flat, similar to \pgcopyname\ and Neon.
This is because \sysname's branches are isolated and access shared data in CXL without coordination: with branch-point coherence, a branch pays no per-access coherence cost (\S\ref{sec-bpc}).
\sysname\ also has the lowest latency at all points.
At 48 branches, it is 12.8$\times$ and 6.7$\times$ faster than Neon for reads and updates, respectively; Neon scales as well, but its accesses cross the network.
\sysname\ is also $\sim$15.0$\times$ faster than the \shareeverythingname\ systems for reads and 6.3$\times$--95$\times$ faster for updates.
Overall, \sysname\ offers the low access latency of a \shareeverythingname\ system and scales like systems that spread branches across machines.

\subsection{Branch-Point versus Per-Access Coherence}
\label{sec-eval-coherence}

We next examine how enforcing coherence only at branch points improves access latency compared to enforcing coherence upon every access. The per-access coherence variant invalidates the corresponding cache lines before every read and flushes them after every write. Figure~\ref{fig-eval-q5} shows the mean latency of each operation of this variant compared to \sysname. As shown, per-access coherence makes point reads, inserts, and updates 8.0$\times$, 8.0$\times$, and 5.6$\times$ slower than in \sysname, respectively, and range reads 29.8$\times$ slower. This is because the variant performs coherence work on every access within an operation, including those to the nodes of the index and of the row map as well as the rows. Range reads suffer the most because each of them reads 100 rows and locates every row through the row map. In contrast, \sysname\ performs no coherence check on a read and no flush on an update. Overall, branch-point coherence keeps accesses free of coherence cost, which would otherwise slow them down by 5.6$\times$--29.8$\times$.

\subsection{Lazy Coherence}
\label{sec-eval-lazy-flushing}

To show lazy coherence's benefit, we compare \sysname\ against a variant that does the parent's flush followed by an eager invalidation of the child (as described in \S\ref{sec-bpc}). We call this variant Eager. We update 100 rows of the parent and then create a branch of it. We measure the latency from the request to create the branch until the branch returns its first read of an inherited row; the measurement thus includes the invalidation that lazy coherence defers to the first access. As shown in Figure~\ref{fig-eval-q7}, lazy coherence lowers the latency by 1.43$\times$, from 68.2\,ms to 47.7\,ms. This is because lazy coherence overlaps the flush and the invalidation. Lazy coherence trades access latency for this gain, because the child's first access to each dirty range incurs an invalidation. What it trades, however, is small: the p99.9 latency of a point read is 0.25\,ms, which is not far from its mean of 0.14\,ms. Overall, by overlapping the flush with the child invalidation, lazy coherence removes much of the cost of branch-point coherence from branch creation.

\subsection{Burst Branch Creation}
\label{sec-eval-batch-fork}

To show the benefit of burst branching, we compare it against creating branches sequentially during a burst. We create 100 branches of a parent that has a table with 10K rows (100 bytes each), and measure the latency from the creation request until all 100 branches are ready. Figure~\ref{fig-eval-q6} shows the result. As shown, burst branching makes the branches ready 6.6$\times$ faster than creating the branches one at a time. This is because it eliminates the duplicate flushes and cache invalidations. In principle, burst branching should take about as long as creating a single branch, because the coherence work is done once and the children invalidate in parallel. In our current implementation, however, it still takes about 8$\times$ longer than creating a single branch (\S\ref{sec-eval-branching}), due to inefficiencies in the launcher that starts the children. We leave fixing this to future work. Overall, with burst branching, the coherence work of a burst is not tied to the number of branches created.

\subsection{Row- versus Page-Based Access and Copy}
\label{sec-eval-row-page}
\begin{figure}[t]
    \centering
    \captionsetup{justification=centering}
    \begin{minipage}[t]{1.62in}
      \centering
    \includegraphics[scale=0.30]{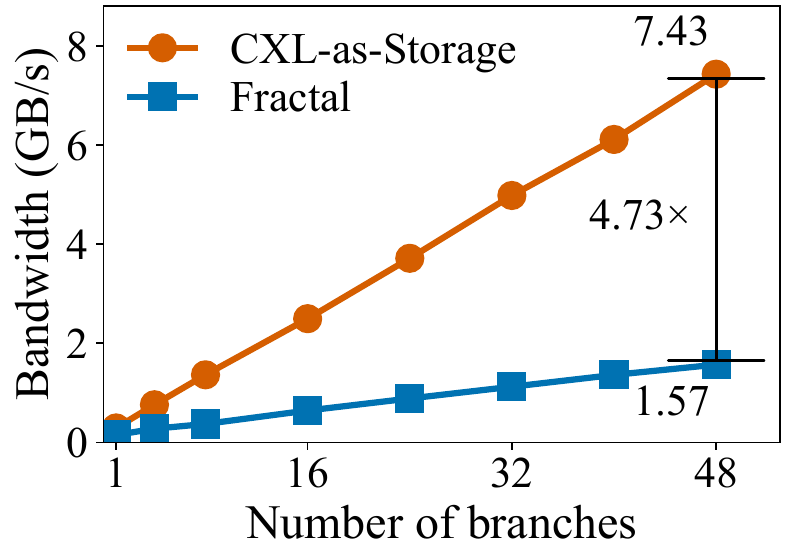}%
    \vspace{-0.03in}
    \rcaption{fig-eval-q4}{Row- vs.\ page-based access}{}
    \end{minipage}%
    \hfill%
    \rule[-0.93cm]{0.15mm}{3.57cm}%
    \hfill%
    \begin{minipage}[t]{1.62in}
      \centering
    \includegraphics[scale=0.30]{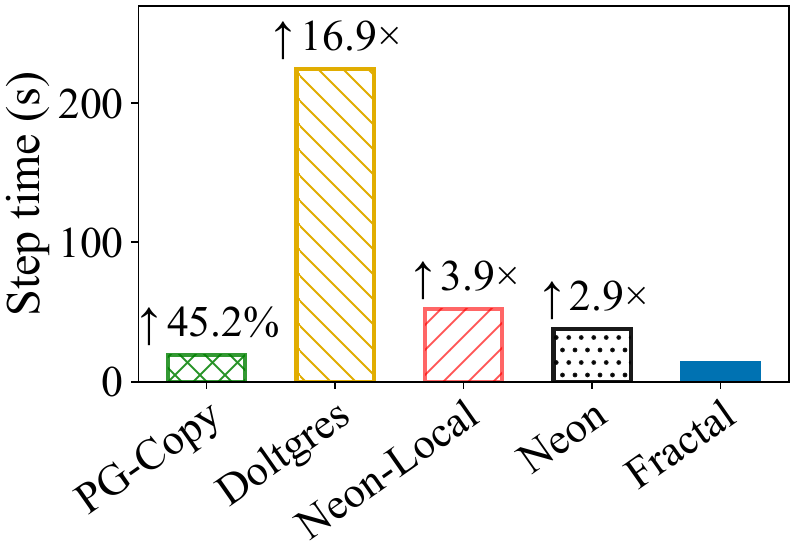}%
    \vspace{-0.03in}
    \rcaption{fig-eval-agentic}{Agentic workload: RL step time}{}
    \end{minipage}
    \vspace{-0.193in}
\end{figure}

We next examine the benefits of \sysname's row-granular access and copy. We do so by comparing \sysname\ against \cxlstoragename\ (\sref{sec-rationale}), in which pages reside in CXL, and a host copies a whole page into its buffer pool to access a row, and an update copies an entire page. We run an experiment with a database of 2.4M rows that have the format of the \texttt{stock} table ($\sim$335 bytes each). Every branch serves 1,000 transactions per second; a transaction accesses ten rows chosen uniformly at random, with 95\% reads and 5\% updates. We compare how much CXL bandwidth and capacity each design consumes.

Figure~\ref{fig-eval-q4} shows the bandwidth each design consumes as the number of branches grows. \sysname\ consumes far less bandwidth than \cxlstoragename: with 48 branches, it consumes 1.57\,GB/s, whereas \cxlstoragename\ consumes 7.43\,GB/s (4.7$\times$ more). This is because \sysname\ reads and writes only the rows that a transaction accesses, whereas \cxlstoragename\ copies and writes a page to read and update a row. 
Because all branches share the limited bandwidth of CXL memory, \cxlstoragename\ reaches this limit with far fewer branches than \sysname.
We next measure memory consumption. Each branch updates 5\% of the rows chosen uniformly at random, and we compare the memory that each design has allocated before and after the updates. The updates add 32.3\,GB of CXL memory in \cxlstoragename\ but only 4.0\,GB in \sysname\ (8.0$\times$ less). This is because \cxlstoragename\ copies an entire page upon the first update to any of its rows; a page holds about two dozen rows, so updates to 5\% of the rows touch most pages. \sysname, in contrast, copies only the updated rows and the nodes of the row map that lead to them (\S\ref{sec-row}). Because the CXL memory capacity is fixed for a pod, \cxlstoragename\ also exhausts it with far fewer branches. Overall, accessing and copying at row granularity consumes far less bandwidth and capacity of CXL, which lets \sysname\ scale to many more branches than a page-based design.

\subsection{Agentic Workload}
\label{sec-eval-agentic}

Finally, we evaluate \sysname\ on an agentic application workload: rollouts of a GRPO training step~\cite{grpo}. We build an order-fulfillment environment on the CH-benCHmark database with $W=40$, modeled on the environments of Agent World Model~\cite{awm}. Here, an agent acts on the database through tools and is rewarded based on the resulting database state. The agent has six tools, each of which runs TPC-C transactions~\cite{tpcc}. A rollout takes two or three LLM turns and issues about 49,000 SQL statements (25\% writes) including scoring. For deterministically comparing the systems, we run the workload once against the LLM and record the traces (including LLM time). We then replay this trace on all systems. We use Claude Haiku~5.5 as the LLM.   

A training step runs 8 tasks with 8 rollouts each and thus creates 64 branches of a parent at once. We measure step time from the branch creation requests until the last rollout is scored (includes recorded LLM time, database accesses, and scoring time). 
Figure~\ref{fig-eval-agentic} shows the result. As shown, \sysname\ completes the step the fastest. Doltgres, \neonlocalname, and Neon are 2.9--16.9$\times$ slower because of their high access latency, which a step pays on every one of its millions of statements. \pgcopyname\ pays its high branching latency only once per step and is thus the closest, at 45\% slower.
This gap is still significant: RL training runs hundreds of such steps, and the gap widens with a larger database. 
\pgcopyname\ also consumes 22$\times$ more resources than \sysname\ to host the branches as it copies the entire database. Overall, by offering low branching and access latency and scaling well, \sysname\ makes an agentic application faster.

\section{Related Work}
\label{sec-related}

\paragraph{Branchable Data Systems.} Many modern databases provide branching for agentic workloads~\cite{dolt, neon, lakebase, xata, turso, tigerdata} (see \sref{sec-bdb}). Branching is also supported in other data systems such as file systems~\cite{wang2026fork, agentfs}, lakehouses~\cite{lakehouse-agent}, streaming systems~\cite{agilelog}, and object stores~\cite{tigris-fork, tiger-fluid-storage}. Earlier storage systems such as Olive~\cite{aguilera2006olive} and TARDiS~\cite{tardis} also provide branching, although they predate agentic workloads. BranchBench~\cite{branchbench} characterizes branchable databases and identifies a trade-off between access latency and branching latency. Our contribution lies in identifying scalability as the missing third axis of this trade-off and realizing that CXL enables a better point in the resulting \conjname\ space. To our knowledge, \sysname\ is the first branchable database atop CXL memory.

\paragraph{Sharing on CXL and Tackling Coherence.} Many prior systems share data across hosts using CXL~\cite{tigon, megalon, borges, cxlalloc, prism}, with different approaches to tackle the lack of coherence. Some realize coherence in software on every access, assuming a small coherent region~\cite{tigon, megalon, prism}. Others limit coherence work on the common path by relying on ownership. For instance, Cxlalloc~\cite{cxlalloc} performs flushes only when ownership may change, while Borges~\cite{borges} avoids fast-path coherence through single-writer semantics. \sysname\ also avoids per-access coherence, but does so by realizing that branches share only immutable data. Thus, coherence is necessary only at branch points. Prism~\cite{prism} also leverages immutability to avoid coherence for SSTables, but still relies on a small coherent region.

\paragraph{Process Forks atop CXL.} CXLfork~\cite{cxlfork} enables process forks across hosts over CXL. At a checkpoint, it copies the state of the process from local DRAM into CXL memory using non-temporal stores. Children restore from this immutable checkpoint with their writes being copied into local memory. Like CXLfork, we also observe that immutable shared state requires no coherence across hosts. \sysname\ takes this observation a step further with branch-point coherence. It keeps the data of all branches in CXL memory, so a branch point flushes and invalidates caches rather than copying data. Furthermore, \sysname\ performs copy-on-write at the granularity of rows, whereas CXLfork does so at the granularity of pages.

\section{Conclusion}
\label{sec-conc}

This paper identifies the \conjname\ trade-off in branchable databases and shows that existing designs heavily sacrifice one of the three \conjname\ properties. We build \sysname, the first branchable database atop CXL, which realizes a better \conjname\ point using branch-point coherence and other novel techniques. As AI agents become pervasive, the systems infrastructure beneath them must become more efficient. Our work takes a step in this direction for branchable databases.

{
   \bibliographystyle{plain}
   \bibliography{all-defs,ds,urls,all-confs}

\begin{thebibliography}{10}

\bibitem{cloudhardware}
{Cloudlab Hardware}.
\newblock \url{https://docs.cloudlab.us/hardware.html}.

\bibitem{cxl30}
{Compute Express Link (CXL) Specification, Revision 3.0}.
\newblock
  \url{https://computeexpresslink.org/wp-content/uploads/2024/02/CXL-3.0-
  Specification.pdf}.

\bibitem{cxl31}
{Compute Express Link (CXL) Specification, Revision 3.1}.
\newblock
  \url{https://computeexpresslink.org/wp-content/uploads/2024/02/CXL-3.1-
  Specification.pdf}.

\bibitem{tiger-fluid-storage}
{Fluid Storage: Forkable, Ephemeral, Durable Infrastructure for the Age of
  Agents}.
\newblock
  \url{https://www.tigerdata.com/blog/fluid-storage-forkable-ephemeral-durable-infrastructure-age-of-agents}.

\bibitem{tigris-fork}
{Fork Buckets Like You Fork Code | Tigris Object Storage}.
\newblock \url{https://www.tigrisdata.com/blog/fork-buckets-like-code/}.

\bibitem{memdisagg}
Marcos~K. Aguilera, Emmanuel Amaro, Nadav Amit, Erika Hunhoff, Anil Yelam, and
  Gerd Zellweger.
\newblock {Memory disaggregation: why now and what are the challenges}.
\newblock {\em {ACM} {SIGOPS} Oper. Syst. Rev.}, 57(1):38--46, 2023.

\bibitem{aguilera2006olive}
Marcos~Kawazoe Aguilera, Susan Spence, and Alistair~C Veitch.
\newblock {Olive: Distributed Point-in-Time Branching Storage for Real
  Systems}.
\newblock In {\em Proceedings of the 3rd Symposium on Networked Systems Design
  and Implementation (NSDI '06)}, San Jose, CA, May 2006.

\bibitem{cxlfork}
Chloe Alverti, Stratos Psomadakis, Burak Ocalan, Shashwat Jaiswal, Tianyin Xu,
  and Josep Torrellas.
\newblock {CXLfork: Fast Remote Fork over CXL Fabrics}.
\newblock In {\em Proceedings of the 30th International Conference on
  Architectural Support for Programming Languages and Operating Systems (ASPLOS
  '25)}, Rotterdam, Netherlands, March 2025.

\bibitem{amaro2023logical}
Emmanuel Amaro, Stephanie Wang, Aurojit Panda, and Marcos~K Aguilera.
\newblock {Logical Memory Pools: Flexible and Local Disaggregated Memory}.
\newblock In {\em Proceedings of the 22nd ACM Workshop on Hot Topics in
  Networks}, pages 25--32, 2023.

\bibitem{aurora-clone}
{Amazon Web Services}.
\newblock {Cloning a Volume for an Amazon Aurora DB Cluster}.
\newblock
  \url{https://docs.aws.amazon.com/AmazonRDS/latest/AuroraUserGuide/Aurora.Managing.Clone.html}.

\bibitem{branchbench}
Elaine Ang, Sam Weldon, In~Keun Kim, Kevin Durand, Kostis Kaffes, and Eugene
  Wu.
\newblock {BranchBench: Aligning Database Branching with Agentic Demands}.
\newblock {\em arXiv preprint arXiv:2604.17180}, 2026.

\bibitem{socrates}
Panagiotis Antonopoulos, Alex Budovski, Cristian Diaconu, Alejandro
  Hernandez~Saenz, Jack Hu, Hanuma Kodavalla, Donald Kossmann, Sandeep Lingam,
  Umar~Farooq Minhas, Naveen Prakash, Vijendra Purohit, Hugh Qu,
  Chaitanya~Sreenivas Ravella, Krystyna Reisteter, Sheetal Shrotri, Dixin Tang,
  and Vikram Wakade.
\newblock {Socrates: The New SQL Server in the Cloud}.
\newblock In {\em Proceedings of the 2019 ACM SIGMOD International Conference
  on Management of Data (SIGMOD '19)}, Amsterdam, Netherlands, June 2019.

\bibitem{linkbench}
Timothy~G. Armstrong, Vamsi Ponnekanti, Dhruba Borthakur, and Mark Callaghan.
\newblock {LinkBench: a Database Benchmark Based on the Facebook Social Graph}.
\newblock In Kenneth~A. Ross, Divesh Srivastava, and Dimitris Papadias,
  editors, {\em Proceedings of the {ACM} {SIGMOD} International Conference on
  Management of Data, {SIGMOD} 2013, New York, NY, USA, June 22-27, 2013},
  pages 1185--1196. {ACM}, 2013.

\bibitem{bendinelli}
Tommaso Bendinelli, Artur Dox, and Christian Holz.
\newblock {Exploring LLM Agents for Cleaning Tabular Machine Learning
  Datasets}.
\newblock {\em arXiv preprint arXiv:2503.06664}, 2025.

\bibitem{agilelog}
Shreesha~G. Bhat, Tony Hong, Michael~A Noguera, Aishwarya Ganesan, and
  Ramnatthan Alagappan.
\newblock {AgileLog: A Forkable Shared Log for Agents on Data Streams}.
\newblock In {\em Proceedings of the ACM SIGOPS 32nd Symposium on Operating
  Systems Principles}, SOSP '26, page 412–429, New York, NY, USA, 2026.
  Association for Computing Machinery.

\bibitem{aurora-dsql}
Marc Brooker, Marc Bowes, Mike Hershey, Zak van~der Merwe, James Morle, and
  Matthys Strydom.
\newblock {Aurora DSQL: Scalable, Multi-Region OLTP}.
\newblock {\em CoRR}, abs/2607.13276, 2026.

\bibitem{dolt-testcontainers}
Dustin Brown.
\newblock {Testcontainers for Go with Dolt}.
\newblock
  \url{https://www.dolthub.com/blog/2024-02-05-testcontainers-for-go-with-dolt/},
  2024.
\newblock DoltHub Blog, February 5, 2024.

\bibitem{gam}
Qingchao Cai, Wentian Guo, Hao Zhang, Divyakant Agrawal, Gang Chen, Beng~Chin
  Ooi, Kian{-}Lee Tan, Yong~Meng Teo, and Sheng Wang.
\newblock {Efficient Distributed Memory Management with RDMA and Caching}.
\newblock {\em Proc. {VLDB} Endow.}, 11(11):1604--1617, 2018.

\bibitem{zippybench}
Zhichao Cao, Siying Dong, Sagar Vemuri, and David~H.C. Du.
\newblock {Characterizing, Modeling, and Benchmarking RocksDB Key-Value
  Workloads at Facebook}.
\newblock In {\em Proceedings of the 18th USENIX Conference on File and Storage
  Technologies (FAST '20)}, Santa Clara, CA, February 2020.

\bibitem{ketteq}
Raouf Chebri.
\newblock {ketteQ Uses Neon Branching for Scenario Analysis}.
\newblock
  \url{https://neon.com/blog/database-branching-for-postgres-with-neon}, 2022.
\newblock Neon Blog, December 6, 2022.

\bibitem{borges}
Haowei Chen, Yiming Xiang, Zhipeng Jia, Yan Sun, Nam~Sung Kim, and Emmett
  Witchel.
\newblock {Borges: A Low-Latency Distributed Shared Log on a CXL Memory/SSD
  Hybrid}.
\newblock In {\em Proceedings of the 32nd ACM Symposium on Operating Systems
  Principles (SOSP '26)}, Prague, Czech Republic, September 2026.

\bibitem{loop}
Kevin Chen, Marco Cusumano-Towner, Brody Huval, Aleksei Petrenko, Jackson
  Hamburger, Vladlen Koltun, and Philipp Kr{\"a}henb{\"u}hl.
\newblock {Reinforcement Learning for Long-Horizon Interactive LLM Agents}.
\newblock {\em arXiv preprint arXiv:2502.01600}, 2025.

\bibitem{chbench}
Richard~L. Cole, Florian Funke, Leo Giakoumakis, Wey Guy, Alfons Kemper, Stefan
  Krompass, Harumi~A. Kuno, Raghunath~Othayoth Nambiar, Thomas Neumann, Meikel
  Poess, Kai{-}Uwe Sattler, Michael Seibold, Eric Simon, and Florian Waas.
\newblock {The Mixed Workload CH-benCHmark}.
\newblock In Goetz Graefe and Kenneth Salem, editors, {\em Proceedings of the
  Fourth International Workshop on Testing Database Systems, DBTest 2011,
  Athens, Greece, June 13, 2011}, page~8. {ACM}, 2011.

\bibitem{tardis}
Natacha Crooks, Youer Pu, Nancy Estrada, Trinabh Gupta, Lorenzo Alvisi, and
  Allen Clement.
\newblock {TARDiS: A Branch-and-Merge Approach To Weak Consistency}.
\newblock In {\em Proceedings of the 2016 International Conference on
  Management of Data}, SIGMOD '16, page 1615–1628, New York, NY, USA, 2016.
  Association for Computing Machinery.

\bibitem{lakebase}
Jasraj Dange, Andrei Dragus, Ali Ghodsi, Haoyu Huang, Yihe Huang, Stas Kelvich,
  Heikki Linnakangas, Hans Norheim, Ippokratis Pandis, Nikita Shamgunov,
  Em~Sharnoff, John Spray, Zhou Sun, Reynold Xin, and Matei Zaharia.
\newblock Lakebase: Serverless postgres over open lake storage.
\newblock {\em Proc. {VLDB} Endow.}, 19(12):4385--4398, 2026.

\bibitem{dolt}
{DoltHub}.
\newblock {Dolt: Git for Data}.
\newblock \url{https://www.dolthub.com/}.

\bibitem{agentfs}
Pekka Enberg.
\newblock {AgentFS with copy-on-write overlay filesystem}.
\newblock \url{https://turso.tech/blog/agentfs-overlay}, 2025.
\newblock Turso Blog, December 31, 2025.

\bibitem{alloydb-agentic}
Amit Ganesh and Sailesh Krishnamurthy.
\newblock {A new, no-compromises database architecture for the agentic era}.
\newblock
  \url{https://cloud.google.com/blog/products/databases/alloydbs-agentic-database-architecture},
  2026.
\newblock Google Cloud Blog, September 24, 2026.

\bibitem{heraclitus}
Shahram Ghandeharizadeh, Richard Hull, and Dean Jacobs.
\newblock Heraclitus: elevating deltas to be first-class citizens in a database
  programming language.
\newblock {\em ACM Trans. Database Syst.}, 21(3):370–426, September 1996.

\bibitem{lambdatune}
Victor Giannakouris and Immanuel Trummer.
\newblock {$\lambda$-Tune: Harnessing Large Language Models for Automated
  Database System Tuning}.
\newblock {\em arXiv preprint arXiv:2411.03500}, 2024.

\bibitem{databricks-agentic-sdlc}
Thibaut Gourdel.
\newblock {Lakebase and Agentic SDLC: Branching Databases for Coding Agents}.
\newblock
  \url{https://databricks.com/blog/lakebase-and-agentic-sdlc-branching-databases-coding-agents},
  2026.
\newblock Databricks Blog, October 8, 2026.

\bibitem{dolt-branch-stats}
Max Hoffman.
\newblock {Thousands of Branch Stats}.
\newblock \url{https://www.dolthub.com/blog/2025-02-13-branch-stats/}, 2025.
\newblock DoltHub Blog, February 13, 2025.

\bibitem{prism}
Kiran Hombal, Jiyu Hu, Marcos~K. Aguilera, Ramnatthan Alagappan, and Aishwarya
  Ganesan.
\newblock {Disk-Based LSMs: An Unexpectedly Good Index for Partly Coherent CXL
  Memory}.
\newblock In {\em Proceedings of the 32nd ACM Symposium on Operating Systems
  Principles (SOSP '26)}, Prague, Czech Republic, September 2026.

\bibitem{megalon}
Jiyu Hu, Seokjoo Cho, Landon Johnson, Kiran Hombal, Shreesha~G Bhat, Marcos~K
  Aguilera, Ramnatthan Alagappan, and Aishwarya Ganesan.
\newblock {MEGALON: Efficient Data Sharing for Partly Coherent CXL Memory}.
\newblock In {\em Proceedings of the 20th USENIX Conference on Operating
  Systems Design and Implementation (OSDI '26)}, Seattle, WA, July 2026.

\bibitem{tigon}
Yibo Huang, Haowei Chen, Newton Ni, Yan Sun, Vijay Chidambaram, Dixin Tang, and
  Emmett Witchel.
\newblock {Tigon: A Distributed Database for a CXL Pod}.
\newblock In {\em Proceedings of the 19th USENIX Symposium on Operating Systems
  Design and Implementation (OSDI '25)}, Boston, MA, July 2025.

\bibitem{pasha}
Yibo Huang, Newton Ni, Vijay Chidambaram, Emmett Witchel, and Dixin Tang.
\newblock {Pasha: An Efficient, Scalable Database Architecture for CXL Pods}.
\newblock In {\em 15th Conference on Innovative Data Systems Research, {CIDR}
  2025, Amsterdam, The Netherlands, January 19-22, 2025}. www.cidrdb.org, 2025.

\bibitem{erpc}
Anuj Kalia, Michael Kaminsky, and David Andersen.
\newblock {Datacenter RPCs can be general and fast}.
\newblock In {\em Proceedings of the 16th Symposium on Networked Systems Design
  and Implementation (NSDI '19)}, Boston, MA, February 2019.

\bibitem{gptuner}
Jiale Lao, Yibo Wang, Yufei Li, Jianping Wang, Yunjia Zhang, Zhiyuan Cheng,
  Wanghu Chen, Mingjie Tang, and Jianguo Wang.
\newblock Gptuner: A manual-reading database tuning system via gpt-guided
  bayesian optimization.
\newblock {\em Proc. VLDB Endow.}, 17(8):1939–1952, April 2024.

\bibitem{pond}
Huaicheng Li, Daniel~S Berger, Lisa Hsu, Daniel Ernst, Pantea Zardoshti, Stanko
  Novakovic, Monish Shah, Samir Rajadnya, Scott Lee, Ishwar Agarwal, et~al.
\newblock {Pond: CXL-Based Memory Pooling Systems for Cloud Platforms}.
\newblock In {\em Proceedings of the 28th ACM International Conference on
  Architectural Support for Programming Languages and Operating Systems, Volume
  2}, pages 574--587, 2023.

\bibitem{autodcworkflow}
Lan Li, Liri Fang, Bertram Ludäscher, and Vetle~I. Torvik.
\newblock {AutoDCWorkflow: LLM-based Data Cleaning Workflow Auto-Generation and
  Benchmark}.
\newblock {\em arXiv preprint arXiv:2412.06724}, 2025.

\bibitem{kinaxis-db}
Angela Lin.
\newblock {We Built a Database!}
\newblock \url{https://www.kinaxis.com/en/blog/we-built-database}, 2021.
\newblock Kinaxis Blog, October 20, 2021.

\bibitem{perfevolve}
Hongyu Lin, Mingyu Li, Weichen Zhang, Yihang Lou, Mingjie Xing, Yanjun Wu, and
  Haibo Chen.
\newblock {A Case for Agentic Tuning: From Documentation to Action in
  PostgreSQL}.
\newblock {\em arXiv preprint arXiv:2605.19988}, 2026.

\bibitem{neon-arch-decisions}
Heikki Linnakangas.
\newblock {Architecture decisions in Neon}.
\newblock \url{https://neon.com/blog/architecture-decisions-in-neon}, 2022.
\newblock Neon Blog, July 8, 2022.

\bibitem{neon-storage}
Heikki Linnakangas.
\newblock {Deep dive into Neon storage engine}.
\newblock \url{https://neon.com/blog/get-page-at-lsn}, 2023.
\newblock Neon Blog, March 30, 2023.

\bibitem{cxlexplore}
Jie Liu, Xi~Wang, Jianbo Wu, Shuangyan Yang, Jie Ren, Bhanu Shankar, and Dong
  Li.
\newblock {Exploring and Evaluating Real-world CXL: Use Cases and System
  Adoption}.
\newblock {\em CoRR}, abs/2405.14209, 2024.

\bibitem{cxlperf}
Jinshu Liu, Hamid Hadian, Yuyue Wang, Daniel~S. Berger, Marie Nguyen, Xun Jian,
  Sam~H. Noh, and Huaicheng Li.
\newblock {Systematic CXL Memory Characterization and Performance Analysis at
  Scale}.
\newblock In {\em Proceedings of the 30th International Conference on
  Architectural Support for Programming Languages and Operating Systems (ASPLOS
  '25)}, pages 1203--1217, Rotterdam, Netherlands, March 2025.

\bibitem{liu-agentfirst}
Shu Liu, Soujanya Ponnapalli, Shreya Shankar, Sepanta Zeighami, Alan Zhu,
  Shubham Agarwal, Ruiqi Chen, Samion Suwito, Shuo Yuan, Ion Stoica, Matei
  Zaharia, Alvin Cheung, Natacha Crooks, Joseph~E. Gonzalez, and Aditya~G.
  Parameswaran.
\newblock {Supporting Our AI Overlords: Redesigning Data Systems to be
  Agent-First}.
\newblock {\em arXiv preprint arXiv:2509.00997}, 2025.

\bibitem{moss-nested-recovery}
J.~Eliot~B. Moss.
\newblock {Log-Based Recovery for Nested Transactions}.
\newblock In {\em Proceedings of the 13th International Conference on Very
  Large Data Bases}, pages 427--432, 1987.

\bibitem{alloydb-storage}
Ravi Murthy and Gurmeet Goindi.
\newblock {AlloyDB for PostgreSQL under the hood: Intelligent, database-aware
  storage}.
\newblock
  \url{https://cloud.google.com/blog/products/databases/alloydb-for-postgresql-intelligent-scalable-storage},
  2022.
\newblock Google Cloud Blog, May 11, 2022.

\bibitem{innodb-page-size}
{MySQL}.
\newblock {MySQL 8.4 Reference Manual: InnoDB Startup Options and System
  Variables}.
\newblock \url{https://dev.mysql.com/doc/refman/8.4/en/innodb-parameters.html}.

\bibitem{neon}
{Neon}.
\newblock {Neon --- Postgres backends for apps and agents}.
\newblock \url{https://neon.com/}.

\bibitem{neon-lifecycle}
{Neon}.
\newblock {Neon Docs: Compute Lifecycle}.
\newblock \url{https://neon.com/docs/introduction/compute-lifecycle}, 2026.

\bibitem{neon-arch}
{Neon}.
\newblock {The lakebase architecture}.
\newblock \url{https://neon.com/docs/introduction/architecture-overview}, 2026.
\newblock Neon Docs, last updated November 21, 2026.

\bibitem{cxlalloc}
Newton Ni, Yan Sun, Zhiting Zhu, and Emmett Witchel.
\newblock {Cxlalloc: Safe and Efficient Memory Allocation for a CXL Pod}.
\newblock In {\em Proceedings of the 31st International Conference on
  Architectural Support for Programming Languages and Operating Systems (ASPLOS
  '26)}, Pittsburgh, USA, March 2026.

\bibitem{lakebase-prewarm}
Hans Norheim.
\newblock {Zero-Downtime Patching in Lakebase Part 1: Prewarming}.
\newblock
  \url{https://databricks.com/blog/zero-downtime-patching-lakebase-part-1-prewarming},
  2026.
\newblock Databricks Blog, March 27, 2026.

\bibitem{pavlo2024}
Andy Pavlo.
\newblock {Databases in 2024: A Year in Review}.
\newblock
  \url{https://www.cs.cmu.edu/~pavlo/blog/2025/01/2024-databases-retrospective.html},
  2025.
\newblock January 2025.

\bibitem{pavlo2025}
Andy Pavlo.
\newblock {Databases in 2025: A Year in Review}.
\newblock
  \url{https://www.cs.cmu.edu/~pavlo/blog/2026/01/2025-databases-retrospective.html},
  2026.
\newblock January 2026.

\bibitem{pg-page-layout}
{PostgreSQL Global Development Group}.
\newblock {PostgreSQL Documentation: Database Page Layout}.
\newblock
  \url{https://www.postgresql.org/docs/current/storage-page-layout.html}.

\bibitem{pg-rollbackto}
{PostgreSQL Global Development Group}.
\newblock {PostgreSQL Documentation: ROLLBACK TO SAVEPOINT}.
\newblock \url{https://www.postgresql.org/docs/current/sql-rollback-to.html}.

\bibitem{pg-transaction-isolation}
{PostgreSQL Global Development Group}.
\newblock {PostgreSQL Documentation: Transaction Isolation}.
\newblock \url{https://www.postgresql.org/docs/current/transaction-iso.html}.

\bibitem{postgres}
{PostgreSQL Global Development Group}.
\newblock {PostgreSQL: The World's Most Advanced Open Source Relational
  Database}.
\newblock \url{https://www.postgresql.org/}.

\bibitem{birdrl}
Ge~Qu, Jinyang Li, Xiaohan Xu, Xiaolong Li, Bowen Qin, Nan Huo, Ziwei Tang,
  Chenhao Ma, and Reynold Cheng.
\newblock {BIRD-RL: Scaling Agentic Reinforcement Learning over Stateful
  Data-Centric Environments}.
\newblock {\em arXiv preprint arXiv:2610.29426}, 2026.

\bibitem{RicciEide:login14}
Robert Ricci, Eric Eide, and CloudLab Team.
\newblock {Introducing CloudLab: Scientific infrastructure for advancing cloud
  architectures and applications}.
\newblock {\em USENIX ;login:}, 39(6), 2014.

\bibitem{databricksblog2}
Pramod Sadalage and Kevin Hartman.
\newblock {Enabling Evolutionary Database Development: Database Branching with
  Lakebase, Continued}.
\newblock
  \url{https://www.databricks.com/blog/enabling-evolutionary-database-development-database-branching-lakebase-part-2},
  2026.
\newblock Databricks Blog, June 5, 2026.

\bibitem{databricksblog3}
Pramod Sadalage and Kevin Hartman.
\newblock {Enabling Evolutionary Database Development: Database Branching with
  Lakebase, the Conclusion}.
\newblock
  \url{https://www.databricks.com/blog/enabling-evolutionary-database-development-database-branching-lakebase-part-3},
  2026.
\newblock Databricks Blog, June 12, 2026.

\bibitem{dolt-three-pillars}
Tim Sehn.
\newblock {The Three Pillars of Agentic AI}.
\newblock
  \url{https://www.dolthub.com/blog/2025-09-08-agentic-ai-three-pillars/},
  2025.
\newblock DoltHub Blog, September 8, 2025.

\bibitem{grpo}
Zhihong Shao, Peiyi Wang, Qihao Zhu, Runxin Xu, Junxiao Song, Xiao Bi, Haowei
  Zhang, Mingchuan Zhang, Y.~K. Li, Y.~Wu, and Daya Guo.
\newblock {DeepSeekMath: Pushing the Limits of Mathematical Reasoning in Open
  Language Models}.
\newblock {\em arXiv preprint arXiv:2402.03300}, 2024.

\bibitem{so-survey-2026}
{Stack Exchange Inc.}
\newblock {Databases}.
\newblock \url{https://survey.stackoverflow.co/2026/technology/data/databases},
  2026.
\newblock Stack Overflow Developer Survey 2026.

\bibitem{stonebraker-hypothetical}
Michael Stonebraker.
\newblock Hypothetical data bases as views.
\newblock In {\em Proceedings of the 1981 ACM SIGMOD International Conference
  on Management of Data}, SIGMOD '81, page 224–229, New York, NY, USA, 1981.
  Association for Computing Machinery.

\bibitem{tigerdata}
Matty Stratton, Jascha Beste, and Noah Hein.
\newblock {Fork First: Zero-Copy Postgres Forks That Make Friday Deploys
  Boring}.
\newblock \url{https://www.tigerdata.com/blog/fast-zero-copy-database-forks},
  2025.
\newblock Tiger Data Blog, October 24, 2025.

\bibitem{demyst}
Yan Sun, Yifan Yuan, Zeduo Yu, Reese Kuper, Chihun Song, Jinghan Huang,
  Houxiang Ji, Siddharth Agarwal, Jiaqi Lou, Ipoom Jeong, Ren Wang, Jung~Ho
  Ahn, Tianyin Xu, and Nam~Sung Kim.
\newblock {Demystifying CXL Memory with Genuine CXL-Ready Systems and Devices}.
\newblock In {\em Proceedings of the 56th Annual IEEE/ACM International
  Symposium on Microarchitecture (MICRO '23)}, Toronto, Canada, October 2023.

\bibitem{lakehouse-agent}
Jacopo Tagliabue and Ciro Greco.
\newblock {Safe, Untrusted, ``Proof-Carrying'' AI Agents: Toward the Agentic
  Lakehouse}.
\newblock {\em arXiv preprint arXiv:2510.09567}, 2025.

\bibitem{tpcc}
{Transaction Processing Performance Council}.
\newblock {TPC Benchmark C Standard Specification, Revision 5.11}.
\newblock
  \url{https://www.tpc.org/TPC_Documents_Current_Versions/pdf/tpc-c_v5.11.0.pdf},
  2010.
\newblock February 2010.

\bibitem{tpch}
{Transaction Processing Performance Council}.
\newblock {TPC Benchmark H (Decision Support) Standard Specification, Revision
  3.0.1}.
\newblock
  \url{https://www.tpc.org/TPC_Documents_Current_Versions/pdf/TPC-H_v3.0.1.pdf},
  2022.

\bibitem{turso}
{Turso}.
\newblock {Turso: The Next Evolution of SQLite}.
\newblock \url{https://turso.tech/}.

\bibitem{wang2026fork}
Cong Wang and Yusheng Zheng.
\newblock {Fork, Explore, Commit: OS Primitives for Agentic Exploration}.
\newblock {\em arXiv preprint arXiv:2602.08199}, 2026.

\bibitem{agentfly}
Renxi Wang, Bilal~El Bouardi, Rifo~Ahmad Genadi, Yongxin Wang, Shu Wang, Fajri
  Koto, Zhengzhong Liu, Timothy Baldwin, and Haonan Li.
\newblock {AgentFly: Scaling Agentic Reinforcement Learning with Unified
  Resource System}.
\newblock {\em arXiv preprint arXiv:2507.14897}, 2026.

\bibitem{awm}
Zhaoyang Wang, Canwen Xu, Boyi Liu, Yite Wang, Siwei Han, Zhewei Yao, Huaxiu
  Yao, and Yuxiong He.
\newblock Agent world model: Infinity synthetic environments for agentic
  reinforcement learning.
\newblock In {\em Proceedings of the 43rd International Conference on Machine
  Learning ({ICML})}, 2026.

\bibitem{cxlchallenges}
Emmett Witchel.
\newblock {Challenges and Opportunities for Systems Using CXL Memory}.
\newblock In Rajiv Gupta, Nael~B. Abu{-}Ghazaleh, Madan Musuvathi, and Dan
  Tsafrir, editors, {\em Proceedings of the 29th {ACM} International Conference
  on Architectural Support for Programming Languages and Operating Systems,
  Volume 3, {ASPLOS} 2024, La Jolla, CA, USA, 27 April 2024- 1 May 2024},
  page~2. {ACM}, 2024.

\bibitem{xata}
{Xata}.
\newblock {Xata -- the branch native Postgres platform}.
\newblock \url{https://xata.io/}.

\bibitem{xu-exploration}
Jiakai Xu, Tianle Zhou, Eugene Wu, and Kostis Kaffes.
\newblock {Toward Systems Foundations for Agentic Exploration}.
\newblock {\em arXiv preprint arXiv:2510.05556}, 2025.

\bibitem{cuasandbox}
Xin Yan, Zhengbo Jiao, Jiaqi Liu, Zhenglin Wan, Siyuan Ma, Xuliang Yu, Tianyi
  Jiang, Chubin Zhang, Pengfei Zhou, Wangbo Zhao, Xingrui Yu, Bo~An, Yang You,
  and Ivor~W. Tsang.
\newblock {CUA-Sandbox: Efficient Environments for Computer-Use Agent
  Reinforcement Learning}.
\newblock {\em CoRR}, abs/2609.32750, 2026.

\bibitem{cocoon}
Shuo Zhang, Zezhou Huang, and Eugene Wu.
\newblock Data cleaning using large language models.
\newblock In {\em 2025 IEEE 41st International Conference on Data Engineering
  Workshops (ICDEW)}, pages 28--32, 2025.

\bibitem{llmia}
Xinxin Zhao, Xinmei Huang, Haoyang Li, Jing Zhang, Shuai Wang, Tieying Zhang,
  Jianjun Chen, Rui Shi, Cuiping Li, and Hong Chen.
\newblock Llmia: an out-of-the-box index advisor via in-context learning with
  llms.
\newblock In {\em 2026 IEEE 42nd International Conference on Data Engineering
  (ICDE)}, pages 2957--2970, 2026.

\bibitem{oasis}
Yuhong Zhong, Daniel~S. Berger, Pantea Zardoshti, Enrique Saurez, Jacob Nelson,
  Dan R.~K. Ports, Antonis Psistakis, Joshua Fried, and Asaf Cidon.
\newblock {Oasis: Pooling PCIe Devices Over CXL to Boost Utilization}.
\newblock In {\em Proceedings of the 31st ACM Symposium on Operating Systems
  Principles (SOSP '25)}, Seoul, Republic of Korea, October 2025.

\bibitem{octopus}
Yuhong Zhong, Fiodar Kazhamiaka, Pantea Zardoshti, Shuwei Teng, Rodrigo
  Fonseca, Mark~D. Hill, and Daniel~S. Berger.
\newblock {Octopus: Enhancing CXL Memory Pods via Sparse Topology}.
\newblock In {\em 23rd USENIX Symposium on Networked Systems Design and
  Implementation (NSDI 26)}, pages 1303--1322, Renton, WA, May 2026. USENIX
  Association.

\bibitem{lupin}
Zhiting Zhu, Newton Ni, Yibo Huang, Yan Sun, Zhipeng Jia, Nam~Sung Kim, and
  Emmett Witchel.
\newblock {Lupin: Tolerating Partial Failures in a CXL Pod}.
\newblock In {\em Proceedings of the 2nd Workshop on Disruptive Memory Systems,
  {DIMES} 2024, Austin, TX, USA, 3 November 2024}, pages 41--50. {ACM}, 2024.

\end{thebibliography}
}

\end{document}